\pdfoutput=1
\documentclass{article}

\usepackage{microtype}
\usepackage{graphicx}
\usepackage{subfigure}
\usepackage{booktabs}

\usepackage{hyperref}

\usepackage[accepted]{cast_preprint}

\newcommand{\sys}{\texorpdfstring{\textsc{Cast}}{Cast}}
\newcommand{\agroup}{agent group}
\newcommand{\agroups}{agent groups}

\newcommand{\Agroups}{Agent groups}
\newcommand{\grp}{group}
\newcommand{\grps}{groups}
\newcommand{\Grp}{Group}
\newcommand{\Grps}{Groups}

\ifdefined\hypersetup
  \hypersetup{
    pdfsubject={Locality-Aware Co-location for Efficient Multi-Agent LLM Inference},
    pdfkeywords={Multi-Agent Systems, LLM Inference, Mixture-of-Experts, Prefix Caching, Agent Placement, Co-location}
  }
\fi

\usepackage{amsmath}
\usepackage{amssymb}
\usepackage{xcolor}
\usepackage{ifthen}
\usepackage[inline]{enumitem}
\usepackage{array}
\definecolor{mydarkblue}{rgb}{0,0.08,0.45}

\providecommand{\Description}[2][]{}

\AtBeginDocument{}

\usepackage{cleveref}

\crefname{figure}{Figure}{Figures}
\Crefname{figure}{Figure}{Figures}
\crefformat{section}{\S#2#1#3}
\crefmultiformat{section}{\S#2#1#3}{ and \S#2#1#3}{, \S#2#1#3}{, and \S#2#1#3}
\Crefformat{section}{\S#2#1#3}
\crefformat{subsection}{\S#2#1#3}
\Crefformat{subsection}{\S#2#1#3}
\crefmultiformat{subsection}{\S#2#1#3}{ and \S#2#1#3}{, \S#2#1#3}{, and \S#2#1#3}
\crefformat{subsubsection}{\S#2#1#3}
\Crefformat{subsubsection}{\S#2#1#3}
\crefmultiformat{subsubsection}{\S#2#1#3}{ and \S#2#1#3}{, \S#2#1#3}{, and \S#2#1#3}

\makeatletter
\AtBeginDocument{\let\cast@caption\caption \def\caption{\ifhmode\unskip\fi\ifx\@captype\cast@figtype\vspace{-2pt}\fi\cast@caption}}
\def\cast@figtype{figure}
\makeatother

\newboolean{publicversion}
\setboolean{publicversion}{true}
\ifthenelse{\boolean{publicversion}}
  {\newcommand{\grumbler}[3]{}}
  {\newcommand{\grumbler}[3]{\textcolor{#1}{\bf #2: {#3}}}}

\usepackage{pifont}


\mlsystitlerunning{\sys: Locality-Aware Co-location for Efficient Multi-Agent LLM Serving}

\begin{document}

\twocolumn[
\mlsystitle{\sys: Locality-Aware Co-location for\texorpdfstring{\\}{ }Efficient Multi-Agent LLM Serving}

\mlsyssetsymbol{equal}{*}

\begin{mlsysauthorlist}
\mlsysauthor{Seungjae Lim}{kaist}
\mlsysauthor{Sukmin Cho}{kaist}
\mlsysauthor{Sumin Lee}{kaist}
\mlsysauthor{Youngjin Kwon}{kaist}
\end{mlsysauthorlist}

\mlsysaffiliation{kaist}{KAIST, Daejeon, Republic of Korea}

\mlsyscorrespondingauthor{Youngjin Kwon}{yjkwon@kaist.ac.kr}

\mlsyskeywords{Multi-Agent Systems, LLM Serving, Mixture-of-Experts, Prefix Caching, Agent Placement, Co-location}

\vskip 0.3in

\begin{abstract}
Multi-agent systems repeatedly invoke identifiable agents over growing
contexts, creating substantial opportunities for prefix KV reuse.
Whether these opportunities become cache hits depends on which agents
share a serving instance: their KV traffic determines prefix survival,
and missed prefixes introduce prefill that delays co-located decoding.
On Mixture-of-Experts models, the same grouping also determines
expert-weight sharing. Therefore, agent placement changes both the work
that the serving system must perform and its execution cost.
We present \sys{}, which determines which agents to co-locate into
serving-level \emph{\agroups} using a cost model that jointly predicts
prefix retention, missed-prefill demand, and shared step time from
reusable agent profiles. Its runtime adapts placement as workloads
change while preserving reusable KV.
Across four multi-agent workflows, \sys{} reduces mean call latency
by up to 44\% and mean job completion time by up to 42\% relative to Agentix.
\end{abstract}

]

\printAffiliationsAndNotice{}

\section{Introduction}
\label{sec:introduction}

LLM serving systems typically route and schedule individual requests based on
resource demands, cache affinity, and instance load. Multi-agent systems
(MAS)~\cite{fourney2024magentic,hong2024metagpt,gottweis2026accelerating} expose
additional structure: requests come from identifiable, role-specialized agents
invoked repeatedly as a task progresses. Each agent has its own system prompt
and tool set, and successive invocations within a task often extend its previous
context, creating opportunities to reuse long prefixes~\cite{zheng2024sglang}. Agents differ in prompt
and output lengths and in the intervals between calls, making agent identity
useful for anticipating reuse and execution demand. On Mixture-of-Experts (MoE)
models, their role-specific inputs also produce recurring expert selections.
These characteristics create an opportunity to organize serving resources around
the agents that generate requests.

Realizing this reuse requires more than returning a call to its previous
serving instance: its prefix must survive until the call returns.
Whether it survives depends on the KV traffic of the other agents
sharing that instance. The same cache competition may preserve prefixes
for agents that return quickly while evicting those needed later.
Agent placement thus changes effective prefill demand.
Its consequences also extend to decoding: under chunked prefill,
recomputing an evicted prefix lengthens steps shared with other calls~\cite{Agrawal2024taming}.
Therefore, a cache miss can delay an agent whose own prefix remains
cached, especially when its long output exposes it to many such steps.
Placement determines both which prefixes survive and whose decoding
pays for the misses.

On MoE models, placement offers an additional
benefit. These models underpin many recent frontier open-weight
LLMs~\cite{yang2025qwen3,agarwal2025gpt,zeng2025glm,team2025kimi}.
During memory-bound decoding, a batch reads the union of expert weights
selected by its tokens. Calls from the same agent tend to activate
overlapping experts. Grouping them can reduce weight reads.
This saving must be weighed against the cache contention and prefill
interference that grouping introduces.
We define an \emph{\agroup} as the set of agents co-located on the
same serving instance, a serving-level abstraction distinct from
application-level agent teams.
Our central observation is that \grp{} composition determines both
the work remaining after prefix reuse and the cost of executing it:
deciding which agents should be cast together on a serving instance
directly shapes inference latency.

Existing systems leave \grp{} composition largely outside their optimization
objectives. MAS-aware and cache-aware systems improve reuse through
cache-affinity routing, program-aware scheduling, and workflow-informed cache
management~\cite{yuan2026dualmap,luo2026agentix,pan2026kvflow,kang2026thunderagent}.
Yet routing toward a cached prefix does not ensure that it survives: its
survival depends on which agents compete for cache. Nor does maximizing
reuse alone minimize latency, because the remaining misses can stall co-located
decoding. MoE serving systems optimize expert activation and execution through
routing and scheduling~\cite{gupta2024lynx,yu2025efficient,choi2026eldr}. However,
reducing expert reads can be counterproductive if that grouping
introduces greater prefill interference. Consequently, these approaches lack a
common basis for deciding which agents should be co-located on the same serving instance. That decision
requires predicting how \grp{} composition changes prefix retention,
missed-prefill demand, and shared execution cost, and weighing their combined
effect on latency.

Making this decision requires predicting the effects of a candidate \agroup{} before it executes. Cache
retention determines missed-prefill demand, which changes shared step time and
hence how long running calls occupy KV capacity. Expert-read cost also depends
on decode-batch composition. An observed hit rate or step time reflects the
current \grp{}. Treating it as a fixed agent characteristic can misrank
alternatives. Trying candidates online instead disrupts cached state and incurs
the cost of unfavorable placements. A placement mechanism must derive
candidate-dependent demand and execution costs from reusable profiles and adapt
as load and agent behavior change.

We present \sys{}, a serving system that performs cost-aware \grp{} formation and maintains \agroups{}
for data-parallel (DP) MoE serving. Its core is an \emph{Agent Placement Cost Model}
that combines hardware measurements with agent profiles of call rates, prompt
and output lengths, prefix-reuse opportunities, and expert selections. Instead of using realized cache hits as an agent property, it profiles which prefixes
could be reused at different retention times. For each candidate, it jointly
estimates cache retention, missed-prefill demand, and shared engine step time,
including expert overlap, through fixed-point iteration. The objective weights
step time by each agent's effective prefill and decode demand, placing reuse,
interference, and expert reads in a common execution-cost estimate.

Three runtime components maintain the placement. A \emph{DP Router} routes calls
within each agent's eligible ranks using prefix affinity and available KV
capacity. A \emph{Runtime Monitor} updates profiles and reevaluates placements
as demand and behavior change, accounting for overload-induced waiting and
preserving reusable KV during moves. A \emph{Prefix Cache Garbage Collector}
reclaims prefixes that the MAS framework identifies as no longer reusable.

We implement \sys{} on vLLM~\cite{kwon2023efficient} and evaluate
AutoGen~\cite{wu2023autogen} workflows on SWE-bench, AppWorld,
GDPval, and GAIA across two GPU testbeds.
With Qwen3-30B-A3B, \sys{} reduces mean call latency, P99 call latency,
and mean job completion time by 11--44\%, 29--64\%, and 11--42\%
relative to Agentix~\cite{luo2026agentix} on two DP ranks,
and by 1--23\%, 2--33\%, and 1--19\% on four ranks.
Prefix retention and reduced prefill--decode interference
contribute more than expert-read savings.
Predicted costs agree with measured mean call latency rankings
(Spearman $\rho=0.92$--$0.99$ across ten placements per workflow).
Further experiments demonstrate runtime adaptation, eight DP ranks,
GLM-4.7-Flash, gpt-oss-20b, and KV offloading.
These results show that \grp{} composition improves MAS serving
beyond cache-affinity routing by shaping prefix retention
and shared execution costs.

\section{Background}
\label{sec:background}

This section describes two emerging trends that define the target
of \sys{}: Mixture-of-Experts models in model architecture
(\Cref{subsec:moe}) and multi-agent systems in LLM applications
(\Cref{subsec:mas}).

\begin{figure}[t]
  \centering
  \includegraphics{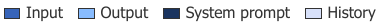}\\
  \vspace{-1.5pt}
  \hspace*{12.6bp}\subfigure[Input/output lengths]{\hspace*{-12.6bp}\includegraphics{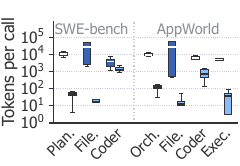}\hspace*{12.6bp}\label{fig:bg-agent-io-hit-a}}\hspace*{-12.6bp}\null\hfill
  \hspace*{12.3bp}\subfigure[Prefix reusability]{\hspace*{-12.3bp}\includegraphics{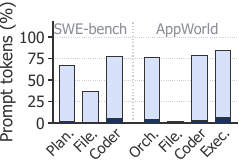}\hspace*{12.3bp}\label{fig:bg-agent-io-hit-b}}\hspace*{-12.3bp}\null
  \caption{Agent characteristics in MAS workflows.}
  \Description{Two panels side by side with one column per agent, seven agents of two workflows (SWE-bench and AppWorld,
    named at the top of each panel). (a) Box plots of input and output tokens per call on a log axis; median inputs range from
    3.8K tokens (SWE-bench's Coder) to 27.6K (AppWorld's FileSurfer) and median outputs from 12 tokens (AppWorld's FileSurfer) to
    1,232 (SWE-bench's Coder). (b) Stacked bars of the reusable share of each agent's prompt tokens, nearly all of it history: 67
    percent for SWE-bench's Planner, 37 percent for its FileSurfer, 77 percent for its Coder, and 77, 1, 78, and 85 percent for
    AppWorld's Orchestrator, FileSurfer, Coder, and Executor.}
  \label{fig:bg-agent-io-hit}
\end{figure}

\subsection{Mixture-of-Experts}
\label{subsec:moe}
Mixture-of-Experts has become the de facto architecture
of recent frontier open-weight models~\cite{yang2025qwen3,agarwal2025gpt,zeng2025glm,team2025kimi}.
In each Transformer layer, a set of expert feed-forward networks
(FFNs) replaces the dense FFN, and a lightweight router selects
the top-$k$ experts for each token.
This sparse activation allows the model to scale its parameter
count without a proportional increase in per-token compute.
Serving such models raises two execution costs that this work exploits.
During memory-bound decoding, a batch reads the weights of every expert its tokens select. Memory traffic thus grows with the \textit{active expert union}. Lynx~\cite{gupta2024lynx}, ELDR~\cite{choi2026eldr}, and METRO~\cite{yu2025efficient} reduce or balance it through routing and scheduling.
Prefill and decode also interfere: under chunked prefill,
co-batched prompt tokens lengthen shared decode steps~\cite{Agrawal2024taming}.
Prefill--decode (PD) disaggregation avoids this interference by
running the two phases on separate
instances~\cite{zhong2024distserve,patel2024splitwise}.
ExpertPlex shares expert weights across phases while separating
attention by phase~\cite{wu2026expertplex}.

\subsection{Application: Multi-Agent Systems}
\label{subsec:mas}
\begin{figure}[t]
  \centering
  \subfigure[Prefix-cache hit rate and mean call latency]{\includegraphics{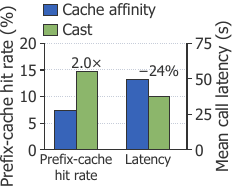}\label{fig:mot-prefix-cache-a}}\hfill
  \hspace*{3.4bp}\subfigure[Reuse distance]{\hspace*{-3.4bp}\includegraphics{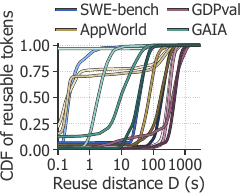}\hspace*{3.4bp}\label{fig:mot-prefix-cache-b}}\hspace*{-3.4bp}\null
\caption{(a) Cache-affinity routing (Agentix) vs.\ \sys{}'s placement. (b) Reuse distances per agent in four AutoGen workflows.}
\Description{Accounting for agent-specific prefix reuse distances improves cache hit rate and reduces call latency. (a) Cache-affinity-aware routing versus \sys{}'s placement. (b) Prefix reuse-distance distributions across agents in AutoGen workflows for four datasets. (a) With the same recorded calls, placement increases the prefix-cache hit rate from 7.4 to 14.7 percent
    and reduces mean call latency from 49.7 to 37.6 seconds.
    (b) Each curve represents one agent, colored by workflow. Median reuse distances vary across agents:
    0.2 to 191 seconds in SWE-bench, 0.2 to 172 seconds in AppWorld, 2 to 34 seconds in GAIA,
    and 298 to 495 seconds in GDPval.}
  \label{fig:mot-prefix-cache}
\end{figure}

Multi-agent systems (MAS) are an emerging class of LLM applications for complex, multi-step tasks that benefit from decomposition, specialization, and tool use~\cite{wu2023autogen, guo2024large}.
Their applications span software
engineering~\cite{hong2024metagpt,phan2024hyperagent}
and tasks involving web browsing, file handling, and tool
use~\cite{fourney2024magentic,hu2025owl,hu2025automated}.

In MAS, a task proceeds through repeated, interleaved calls to
role-specialized agents that invoke LLMs and use tools~\cite{wu2023autogen,li2023camel,fourney2024magentic}.
This design results in two unique characteristics.
First, each agent's role, system prompt, and tools shape its
input and output distributions, which differ substantially
across agents (\Cref{fig:bg-agent-io-hit}(a)).
Second, agent outputs and tool results accumulate in the context,
making successive invocations of an agent share a long common
prefix and creating substantial reuse opportunities
(\Cref{fig:bg-agent-io-hit}(b)). Serving systems exploit this reuse through prefix caching,
which retains KV states for reuse by later calls sharing
the same prompt prefix~\cite{zheng2024sglang}.

Recent research on MAS serving has also recognized the high
prefix reusability of agent workloads.
However, long prompts and the tokens accumulated as tasks
progress can create substantial cache pressure, evicting
reusable prefixes before subsequent agent invocations~\cite{pan2026kvflow}.
This prevents potential reuse from translating into actual
cache hits.
To improve realized reuse,
ThunderAgent~\cite{kang2026thunderagent} and KVFlow~\cite{pan2026kvflow} use workflow
and program information to manage prefix caches, while
DualMap~\cite{yuan2026dualmap} and Agentix~\cite{luo2026agentix}
incorporate cache affinity when distributing requests
across serving instances.

\section{Motivation}
\label{sec:motivation}
\begin{figure}[t]
  \centering
  \includegraphics{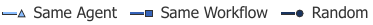}\\
  \vspace{-1.5pt}
  \hspace*{10.8bp}\subfigure[By decode batch size]{\hspace*{-10.8bp}\includegraphics{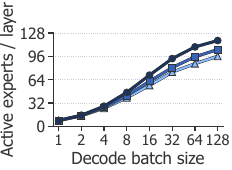}\hspace*{10.8bp}\label{fig:mot-expert-union-a}}\hspace*{-10.8bp}\null\hfill
  \hspace*{0.6bp}\subfigure[By agents in a batch]{\hspace*{-0.6bp}\includegraphics{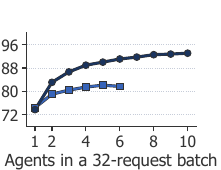}\hspace*{0.6bp}\label{fig:mot-expert-union-b}}\hspace*{-0.6bp}\null
\caption{Distinct experts per layer in Qwen3-30B-A3B (128 experts, top-8). (a) Batches from one agent, one workflow, or all workflows. (b) 32-request batches shared by several agents.}
  \Description{Agents exhibit expert selection locality in Qwen3-30B-A3B (128 experts, top-8). (a) Distinct experts activated per layer versus decode batch size, with batches drawn from one agent, one workflow, or all workflows. (b) Distinct experts activated per layer versus the number of agents contributing equally to a 32-request batch. (a) Active experts per layer grow with the decode batch size for all three batch types, fastest for
    random batches; at 32 requests, same-agent batches activate 74.4 experts, same-workflow batches 80.7, and random
    batches 93.0. (b) Spreading 32 requests over more agents raises the count; within one workflow it levels off at
    about 82 experts, while agents drawn from all workflows reach 93 at ten agents.}
  \label{fig:mot-expert-union}
\end{figure}

Multi-agent systems (MAS) repeatedly invoke agents with role-specific prompts,
tools, and accumulated histories. These calls expose two forms of locality:
reusable prefixes across invocations and recurring expert selections on MoE
models.
Exploiting both requires deciding which agents should be co-located on the
same serving instance.
We define an \emph{\agroup} as a set of agents co-located on the same serving
instance. Agents within a \grp{} share KV cache capacity and execution
resources, making their inference costs interdependent.
The central difficulty is that \grp{} formation changes both the work its
agents require and the execution costs they impose on one another.

\subsection{Serving Architecture and Placement Scope}
\label{subsec:serving-architecture}

We consider a data-parallel MoE deployment in which each serving instance,
called a \emph{DP rank}, holds a model replica and maintains its own KV cache.
When a replica spans multiple GPUs, expert parallelism (EP) partitions its
expert weights across those GPUs. Agent placement assigns each agent a set of
DP ranks eligible to serve its calls.
Calls from the same agent within a task form a \emph{chain}, and the time
from the end of one call in a chain to the arrival of the next, including tool
execution and intervening calls to other agents, is that call's \emph{reuse
distance}. Returning a chain to the same rank enables prefix reuse, while the
\agroup{} assigned to that rank determines which agents compete for cache capacity and share execution.

\subsection{Placement Changes Both Demand and Execution Cost}
\label{subsec:group-effects}

\paragraph{Cache affinity does not guarantee reuse.}
A call can return to its previous rank after its prefix has been evicted.
\autoref{fig:mot-prefix-cache} shows that reuse distances vary across agents
and that accounting for them improves realized reuse over cache-affinity
routing. Whether a prefix survives depends on the KV traffic of the entire
\grp{}: co-located agents can evict it before its next use. The same reduction
in retention may preserve reuse for an agent that returns quickly while
eliminating it for one that returns later. Consequently, an agent's effective
prefill demand is not a fixed property of its calls. It depends on which
agents share its cache.

\paragraph{Co-location creates competing execution effects.}
During memory-bound MoE decoding, overlapping expert selections reduce the
union of expert weights fetched from HBM.
\autoref{fig:mot-expert-union} shows that, at the same batch size, requests
from the same agent activate fewer distinct experts than requests mixed
across workflows. This creates an opportunity to reduce expert traffic
through placement.

\begin{figure}[t]
  \centering
  \hspace*{10.4bp}\subfigure[Mean call latency]{\hspace*{-10.4bp}\includegraphics{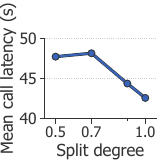}\hspace*{10.4bp}\label{fig:mot-pd-split-a}}\hspace*{-10.4bp}\null\hfill
  \hspace*{10.4bp}\subfigure[TPOT]{\hspace*{-10.4bp}\includegraphics{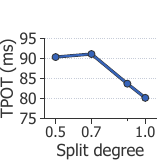}\hspace*{10.4bp}\label{fig:mot-pd-split-b}}\hspace*{-10.4bp}\null\hfill
  \hspace*{11.6bp}\subfigure[Throughput]{\hspace*{-11.6bp}\includegraphics{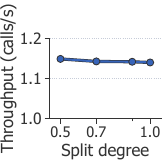}\hspace*{11.6bp}\label{fig:mot-pd-split-c}}\hspace*{-11.6bp}\null
\caption{Input-heavy (8K in, 32 out) vs.\ output-heavy (1K in, 1K out) calls on two DP ranks. Split degree is the share of each call type on its own rank, from 0.5 (fully mixed) to 1 (fully separated).}
  \Description{Effect of the routing split between two DP ranks for input-heavy (8K input, 32 output tokens) and output-heavy (1K input, 1K output tokens) calls. The routing split $\alpha$ ranges from fully mixed ($0.5$) to fully separated ($1$). Three small line plots against alpha at 0.5, 0.7, 0.9, and 1.0. (a) Mean call latency falls from 47.7
    seconds at alpha 0.5 to 42.6 seconds at 1.0 and (b) TPOT from 90.4 to 80.2 milliseconds, both by 11 percent, with no gain
    between 0.5 and 0.7; (c) throughput stays between 1.14 and 1.15 calls per second.}
  \label{fig:mot-pd-split}
\end{figure}

However, co-location also creates cache contention. Prefix
misses induced by this contention introduce prefill work that can lengthen shared decode steps under
chunked prefill. \autoref{fig:mot-pd-split} illustrates this interference:
separating input-heavy and output-heavy calls reduces latency and TPOT.

The cost of this interference depends on how many decode steps
are exposed to it. Co-locating two agents may
save expert reads yet introduce enough prefill to slow a third agent with
long outputs. Thus, neither an agent's cache affinity nor its expert overlap
alone determines whether a \grp{} is beneficial.

\subsection{Challenges in Forming and Maintaining Agent Groups}
\label{subsec:challenge}

\paragraph{Predicting the effects of an unseen \agroup.}
Placement must be evaluated before a candidate \grp{} executes, yet the
quantities needed to evaluate it depend on that very placement. Changing
an agent's peers changes cache retention, which changes missed-prefill
demand. That demand then interferes with the \grp{}'s decoding, whose
expert-read cost also depends on batch composition.

Measurements from the current placement do not directly resolve this
dependency. An observed prefix-cache hit rate reflects the current cache competitors,
and an observed execution time reflects the current mixture of prefill,
decode, and expert selections. Therefore, treating either as a fixed per-agent property
can misrank alternative placements. Trying every candidate online
would instead disturb cached state and incur the costs of unfavorable
placements.

Existing optimization criteria capture only parts of this dependency.
Cache-affinity routing favors returning to cached state yet does not
by itself predict whether that state will survive under a different \grp{}.
Expert-locality optimization targets shared expert traffic yet does not
capture the prefill induced by cache contention. Raw-token balancing misses
the computation avoided through reuse.

\begin{figure}[t]
  \centering
  \begin{minipage}[b]{0.6\columnwidth}
    \centering
    \includegraphics{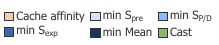}\\
    \vspace{-3.5pt}
    \hspace*{11.6bp}\subfigure[Costs]{\hspace*{-11.6bp}\includegraphics{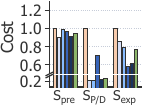}\hspace*{11.6bp}\label{fig:mot-input-drift-a}}\hspace*{-11.6bp}\null\hfill
    \hspace*{14.6bp}\subfigure[Mean call lat.]{\hspace*{-14.6bp}\includegraphics{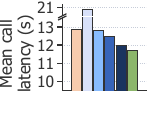}\hspace*{14.6bp}\label{fig:mot-input-drift-b}}\hspace*{-14.6bp}\null
  \end{minipage}\hfill
  \begin{minipage}[b]{0.39\columnwidth}
    \centering
    \hspace*{6.8bp}\subfigure[Picked per load]{\hspace*{-6.8bp}\includegraphics{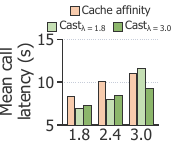}\hspace*{6.8bp}\label{fig:mot-input-drift-c}}\hspace*{-6.8bp}\null
  \end{minipage}
\caption{$S_\mathrm{pre}$: prefix-cache misses only (\Cref{sec:design-token-demand}), $S_\mathrm{exp}$: expert union over ranks, $S_\mathrm{P/D}$: input$\times$output rate over ranks, and Mean: normalized average. (a) Costs as ratios to cache affinity and (b) mean call latency on SWE-bench. (c) AppWorld mean call latency at 1.8, 2.4, and 3.0 tasks/min of the placements picked for 1.8 and 3.0.}
  \Description{Challenges in predicting the performance of unseen agent groups. (a) Modeled costs, relative to cache affinity, and (b) measured mean call latency on SWE-bench. $S_\mathrm{pre}$ counts only the prefix cache misses of \Cref{sec:design-token-demand}; $S_\mathrm{exp}$ sums the expert union sizes across DP ranks; $S_\mathrm{P/D}$ sums the products of input- and output-token rates per DP rank. Mean averages the three normalized costs. (c) AppWorld call latency of placements selected for different loads, at request rates of 1.8, 2.4, and 3.0 tasks/min. (a) Grouped bars in three columns on a y axis from 0.1 to 1.3, broken between 0.3 and 0.5, each led by cache affinity's bar at 1, then the placements that minimize S pre, minimize S P/D, minimize S exp, and
    minimize Mean, and Cast's. S pre: 0.91, 0.99, 0.97, 0.91, and 0.95. S P/D: 0.22, 0.22, 0.70, 0.24, and 0.25. S exp:
    0.86, 0.80, 0.58, 0.62, and 0.78. (b) The same placements' measured mean call latency on a y axis from 9.5 to 13.5 seconds,
    broken above it to show 19.5 to 21.5 seconds, cache affinity's bar first at 12.9 seconds, then 20.6 (the bar that continues
    into the top band), 12.8, 12.5, 12.0, and 11.7 seconds. (c) Grouped bars at 1.8, 2.4, and 3.0
    tasks per minute, cache affinity's bar first: cache affinity takes 8.3, 10.1, and 11.0 seconds; the placement picked for 1.8
    takes 7.0, 8.0, and 11.6; the one picked for 3.0 takes 7.3, 8.5, and 9.2.}
  \label{fig:mot-input-drift}
\end{figure}

Therefore, the placements that optimize each effect individually differ,
the effects are interdependent, and their contributions to latency
vary across serving scenarios.
In \autoref{fig:mot-input-drift}(a) and (b), minimizing each cost selects a
different placement, and reducing the prefix-cache misses alone can instead
increase call latency.
Even averaging the three normalized costs does not capture the
mutual dependence between cache retention and execution time or
the differences in how much each effect contributes to latency.
These contributions depend on agent call rates, output lengths,
and overall load. \autoref{fig:mot-input-drift}(c) shows that
the relative performance of placements changes with load.
Therefore, the challenge is to derive candidate-dependent demand
and execution costs from reusable per-agent profiles, and combine
them according to how much work each agent contributes.

\paragraph{Maintaining useful \agroups{} as workloads change.}
A placement selected offline need not remain favorable.
During serving, changes in user demand over time can alter the
overall load, while the loads of individual MAS workflows served
together can vary in different ways~\cite{xiang2026servegen}.
In addition, MAS frameworks such as AutoGen~\cite{wu2023autogen}
and LangGraph~\cite{langgraph_custom_workflow} allow developers
to program agent prompts, tools, and orchestration logic,
and production workflows are modified to improve
performance~\cite{hu2025automated, zhang2025aflow,rastenis2026autocover}.
These changes can alter agent execution characteristics and
which placements are favorable.
Therefore, runtime adaptation must reassess candidate \grps{}
using observations collected under the current placement,
while preserving useful cache affinity during placement changes.

\section{{\sys} Design}
\label{sec:design}

\subsection{Overview}
\label{sec:design-overview}

\begin{figure}[t]
  \centering
  \includegraphics[width=\columnwidth]{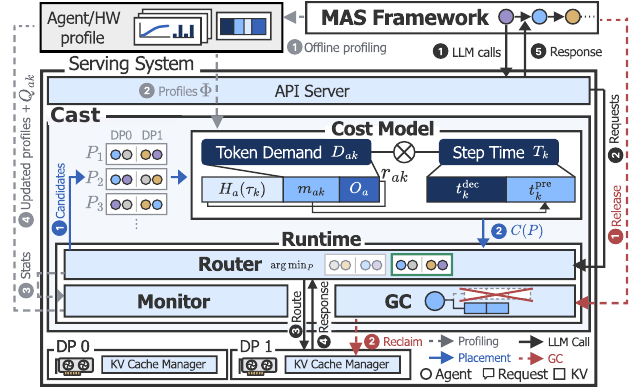}
\caption{Overview of \sys{}.}
  \label{fig:design-overview}
\end{figure}

\sys{} performs cost-aware \grp{} formation based on agent locality and execution
interference and adapts \agroups{} to workload changes
(\Cref{fig:design-overview}).

Because the effects of an unseen \agroup{} cannot be measured
under the current placement (\Cref{subsec:challenge}), \sys{} profiles the
agents and hardware offline, and the \emph{Agent Placement Cost
Model} (\Cref{sec:design-placement}) derives each candidate \grp{}'s
token demand and engine step time from these placement-independent
profiles.
The \emph{\sys{} Runtime} (\Cref{sec:design-runtime}) selects,
applies, and maintains the placement through three components.
The \emph{DP Router} (\Cref{sec:design-router}) searches for the
placement with the lowest predicted cost and, during serving,
forwards each call to a scheduler on one of its agent's eligible DP
ranks by cache affinity and per-rank KV load.
Because a placement selected offline need not remain efficient, the
\emph{Runtime Monitor} (\Cref{sec:design-adaptation}) refreshes the
agent profiles from call records and engine statistics, reevaluates
placements with the cost model plus an overload penalty $Q$ for the
waiting that the execution-cost estimate omits, and hands the result
to the Router.
Finally, the MAS framework knows which prefixes will not be reused
whereas the serving system does not. The \emph{Prefix Cache Garbage
Collector (GC)} (\Cref{sec:design-gc}) takes release signals from the
framework and reclaims those KV blocks, freeing capacity for
reusable prefixes.
\subsection{Agent Placement Cost Model}
\label{sec:design-placement}
\label{sec:design-cost-model}

To compare the performance of unseen \agroups{}, \sys{} estimates the execution
cost of candidate placements from agent and hardware profiles
(\Cref{sec:design-profiling}). The cost is estimated from two components: token
demand, the prefill and decode steps an agent's calls require, which placement
changes through prefix reuse (\Cref{sec:design-token-demand}), and engine step
time, determined by expert overlap and concurrent prefill
(\Cref{sec:design-step-model}).

As shown in \Cref{subsec:challenge}, optimizing individual effects or averaging
their normalized costs does not select the lowest-latency placement. We jointly
model their coupling: prefix retention determines missed-prefill demand, which
affects shared step time together with expert overlap. Step time in turn affects
running KV occupancy and retention.

\paragraph{Placements.}
A placement organizes agents into serving-level \agroups{} with replication,
where each \grp{} corresponds to one DP rank.
Given agent and hardware profiles $\Phi$, we select a placement
$P$ that assigns each agent $a\in\mathcal A$ a nonempty set of
\grps{} $S_a=P(a)\subseteq\mathcal K$, where $\mathcal A$ and
$\mathcal K$ are the agent and \grp{} sets, respectively.
\Grp{} $k$ contains agents
$\mathcal A_k=\{a\in\mathcal A:k\in S_a\}$.
\begin{figure}[t]
  \centering
  \includegraphics{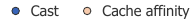}\\
  \vspace{-2.8pt}
  {\setlength{\subfigcapmargin}{-5pt}\hspace*{10.2bp}\subfigure[Prefix-cache hit rate]{\hspace*{-10.2bp}\includegraphics{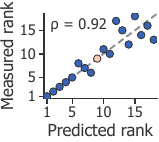}\hspace*{10.2bp}\label{fig:eval-score-terms-a}}\hspace*{-10.2bp}\null}\hfill
  \hspace*{10.2bp}\subfigure[Decode time]{\hspace*{-10.2bp}\includegraphics{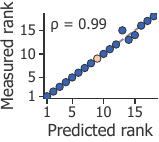}\hspace*{10.2bp}\label{fig:eval-score-terms-b}}\hspace*{-10.2bp}\null\hfill
  \hspace*{9.6bp}\subfigure[Mean call latency]{\hspace*{-9.6bp}\includegraphics{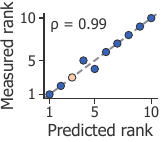}\hspace*{9.6bp}\label{fig:eval-score-terms-c}}\hspace*{-9.6bp}\null
\caption{Predicted versus measured ranks on SWE-bench
with DP2~(4$\times$A6000) at 1.2 tasks/min (1 = smallest).
Dashed lines indicate equal ranks, and $\rho$ denotes Spearman
rank correlation.}
  \Description{Cost-model validation across SWE-bench placements, by rank (1 = smallest). (a), (b) Predicted versus measured ranks of prefix hits and decode time. (c) Rank by predicted cost versus rank by measured mean call latency. Dashed lines mark equal ranks; $\rho$ denotes Spearman rank correlation. Three scatter plots of ranks side by side, 1 for the smallest value, with a dashed diagonal of equal ranks; blue points are
    Cast placements and orange points the cache-affinity placement. (a) Eighteen points, one per placement and instance with the
    cache-affinity placement's two instances averaged into one, ranked by the expected and by the measured hit tokens per second;
    rank correlation 0.92. (b) The same for decode time, rank correlation 0.99. (c) Ten placements ranked by the score and by the
    measured mean call latency agree except that ranks 4 and 5 swap; rank correlation 0.99.}
  \label{fig:eval-score-terms}
\end{figure}

\paragraph{Objective.}
The serving system processes the token demand arriving at each \grp{}
according to its engine's step time.
Therefore, we define the cost function as follows:
\begin{equation}
    \operatorname{Cost}(P\mid\Phi)
    =
    \sum_{k\in\mathcal K}
    \sum_{a\in\mathcal A_k}
    D_{ak}T_k.
    \label{eq:design-objective}
\end{equation}
Calls within a \grp{} share a mean step time $T_k$ on the same DP rank's LLM
engine. Let $D_{ak}$ denote the number of prefill and decode steps required per
unit time by agent $a$'s calls in that \grp{}. This objective combines the
effects through their execution costs: prefix reuse reduces $D_{ak}$, while
expert overlap and concurrent prefill change $T_k$.
Then $D_{ak}T_k$ estimates the aggregate execution time of these
calls per unit time. Therefore, our objective is to find a placement that minimizes the sum of execution costs across all \grps{} in the serving system.

\subsubsection{Profiles}
\label{sec:design-profiling}

\paragraph{Agent profile.}
\sys{} profiles a subset of the workload trace disjoint from
the evaluation trace to exploit execution characteristics
that differ by agent identity.
For each agent $a$, it records the mean prompt length $P_a$,
the mean output length $O_a$, the mean number of calls per task
$n_a$, and the experts selected by each token at each layer.

Prefix reuse is summarized by a \emph{reuse curve} $H_a(t)$:
the expected number of prompt tokens per call that can be reused
if cached prefixes survive for time $t$.
The curve is built from prefix matches between calls in the trace
(Appendix~\ref{sec:app-token-demand}) and thus captures reuse opportunities
independently of the cache hits realized under a particular
placement.
The Monitor updates agent-profile statistics at runtime
(\Cref{sec:design-adaptation}).

\paragraph{Hardware profile.}
Hardware settings differ in compute performance, memory bandwidth,
and available KV capacity, affecting engine step time differently.
Therefore, we measure hardware characteristics alongside offline
agent profiling.
The hardware profile records each rank's KV capacity $M_k$ and
the constants of the step-time model:
the reference time to read all expert weights $t_{\mathrm{wt}}$,
the read cost per KV token $c_{\mathrm{KV}}$,
the computation cost per decode token $c_{\mathrm{dec}}$,
and the additional computation time per prefill token
$c_{\mathrm{pre}}$ (\Cref{sec:design-step-model}).

\subsubsection{Token Demand}
\label{sec:design-token-demand}

Token demand is the aggregate number of prefill and decode steps
required per unit time by the calls assigned to a \grp{}.
Let $r_{ak}$ denote the call rate of agent $a$ on \grp{} $k$
(Appendix~\ref{sec:app-token-demand}) and $m_{ak}$ the number of its
prompt tokens that cannot be reused there.
With a prefill budget of $B$ tokens per step, a call requires
approximately $m_{ak}/B$ prefill steps and $O_a$ decode steps.
Weighting these steps by the call rate gives
\begin{equation}
    D_{ak}
    =
    \underbrace{r_{ak}}_{\text{Call rate}}
    \Big(
    \underbrace{m_{ak}/B}_{\text{Prefill steps per call}}
    +
    \underbrace{O_a}_{\text{Decode steps per call}}
    \Big).
    \label{eq:design-token-demand}
\end{equation}
The call rate and the output length come from the agent profile,
whereas the prefill steps depend on how much of the prompt the
\grp{}'s cache retains.

\paragraph{Missed prefill.}
With a cache retention time of $\tau_k$, agent $a$ can reuse
an average of $H_a(\tau_k)$ prompt tokens per call.
Therefore, the prompt tokens requiring computation are
\begin{equation}
    m_{ak}=P_a-H_a(\tau_k).
    \label{eq:design-missed-prefill}
\end{equation}
Thus, the same agent can have different token demand under
different placements.
The remaining question is how the candidate \grp{} determines
$\tau_k$.

\paragraph{Retention time.}
To account for cache contention within a \grp{}, the model estimates
the time $\tau_k$ for which an unused prefix remains cached.
Retention before eviction depends on the capacity available
to preserve cached prefixes and the KV load imposed on that capacity.

Running calls and inactive cached prefixes share the same KV pool.
Subtracting the KV occupancy $R_k$ of running calls from the total
KV capacity $M_k$ leaves $M_k-R_k$ tokens of capacity
for inactive prefixes.
Let $L_k(\mathcal A_k)$ denote the KV turnover rate, which
approximates how quickly the \grp{}'s calls displace inactive
prefixes from the cache.
The model approximates retention time as
\begin{equation}
    \tau_k
    =
    \underbrace{(M_k-R_k)}_{\text{Available prefix-cache pool}}
    \;\big/\;
    \underbrace{L_k(\mathcal A_k)}_{\text{KV turnover rate}}.
    \label{eq:design-retention}
\end{equation}
Each call allocates KV for missed prompt tokens, refreshes
cached prompt tokens to the most recent end of the LRU order,
and allocates KV for its output tokens.
$L_k(\mathcal A_k)$ accounts for this turnover and early
reclamation by the Prefix Cache GC.
Longer engine step times also cause calls to hold KV longer,
leaving less capacity for retaining prefixes.
The detailed calculations of $R_k$ and $L_k(\mathcal A_k)$ are
provided in Appendix~\ref{sec:app-retention}.
The predicted prefix-reuse rankings closely match the measured
rankings (\Cref{fig:eval-score-terms-a}).
The reuse estimate determines missed-prefill demand and hence $D_{ak}$.
\subsubsection{Engine Step Time}
\label{sec:design-step-model}

Even for the same token demand, execution time varies with the
\grp{}'s expert selections and prefill load.
To capture both, the model expresses the mean step time of
\grp{} $k$ as
\begin{equation}
    T_k
    =
    \underbrace{t_k^{\mathrm{dec}}}_{\text{Decode-only step time}}
    +
    \underbrace{t_k^{\mathrm{pre}}}_{\text{Prefill time per step}},
    \label{eq:design-step-sum}
\end{equation}
the time to execute the decode batch alone plus the additional
time of the prefill tokens co-batched in the same step.

\paragraph{Decode-only step.}
To account for reduced weight reads from expert overlap,
the model uses the agents' profiled expert selections and the
predicted size and agent composition of the decode batch to
estimate the fraction of expert weights read per step, $\alpha_k$
(Appendix~\ref{sec:app-step}).
It applies this fraction to the reference time to read all
expert weights, $t_{\mathrm{wt}}$, and adds the costs of
KV reads and decode-token computation:
\begin{equation}
    t_k^{\mathrm{dec}}
    =
    \underbrace{\alpha_k t_{\mathrm{wt}}}_{\text{Expert read time}}
    +
    \underbrace{t_{\mathrm{run}}(\mathcal A_k)}_{\text{KV \& compute time}}.
    \label{eq:design-baseline-step}
\end{equation}
At a given batch size, greater overlap in expert selections
reduces the amount of expert weights read.
The model estimates $t_{\mathrm{run}}(\mathcal A_k)$ from
the \grp{}'s running KV occupancy and decode token count,
using the hardware-profiled read and computation costs
(Appendix~\ref{sec:app-step}).

\paragraph{Prefill interference.}
To capture how prefix misses delay co-located decoding calls,
the model estimates the prefill tokens per step from the \grp{}'s
missed-prefill token arrival rate $F_k$.
Since each step takes $T_k$ and the model assumes that all incoming
missed prompt tokens are processed, a step carries $F_kT_k$ prefill
tokens on average, each adding the computation time
$c_{\mathrm{pre}}$: $t_k^{\mathrm{pre}}=c_{\mathrm{pre}}F_kT_k$.
Substituting into \Cref{eq:design-step-sum} and solving for $T_k$
gives
\begin{equation}
    T_k
    =
    \underbrace{t_k^{\mathrm{dec}}}_{\text{Decode-only step time}}
    \times
    \underbrace{
        \left[1/(1-F_kc_{\mathrm{pre}})\right]
    }_{\text{Prefill slowdown}}.
    \label{eq:design-step-time}
\end{equation}
Therefore, a prefix miss increases both the affected call's
prefill work and the step time shared by the \grp{}.
Calls with longer outputs experience this additional cost
over more steps.
The calculation of $F_k$ and the derivation of the slowdown are
provided in Appendix~\ref{sec:app-step}.
Predicted and measured per-\grp{} decoding times show close
rank agreement (\Cref{fig:eval-score-terms-b}).

This tradeoff explains why expert overlap alone is insufficient
for placement.
Co-locating agents may save expert reads while introducing
enough prefill to slow long-output calls.
Separating prefill-heavy agents protects those calls
while concentrating prefill demand on ranks serving those agents.
The model evaluates both this benefit and the concentrated load.

\paragraph{Model scope.}
The model approximates execution with mean rates and lengths at
request granularity, which preserves what placement comparison
needs: \grp{}-dependent demand, expert-read cost, and the prefill
exposure of decoding calls.
Therefore, the model ranks candidate placements instead of
predicting absolute latency.
Predicted costs rank placements as measured mean call latency does,
achieving a Spearman rank correlation of 0.99 on SWE-bench
(\Cref{fig:eval-score-terms-c}) and 0.92--0.99 across the four
workloads. Full ranking results and latency comparisons under
cost-model ablations appear in Appendix~\ref{sec:appendix-score}.

\subsection{{\sys} Runtime}
\label{sec:design-runtime}
\begin{figure}[t]
  \centering
  \includegraphics[width=\columnwidth]{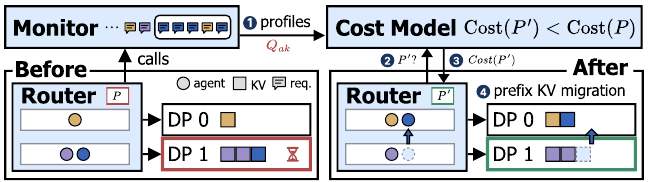}
\caption{Runtime adaptation from $P$ to $P'$: profiles refreshed from a recent window of calls~(\ding{182}), the cost of $P'$ queried~(\ding{183}), $P'$ installed if it costs less~(\ding{184}), and a moving chain brings its prefix KV~(\ding{185}).}
\Description{Runtime adaptation from the current placement $P$ (Before) to $P'$ (After). The Monitor refreshes the agent profiles from a recent window of calls every period~(\ding{182}), queries the Cost Model for candidate $P'$~(\ding{183}), and instructs the Router to install $P'$ when it costs less than $P$~(\ding{184}), while a chain moving to a new DP rank brings its prefix KV with it~(\ding{185}). Top: the Monitor holds a strip of recent calls in the agents' colours with a window over the latest ones; an arrow
    labelled profiles, periodic, leads to the Cost Model, which states that the cost of P' is less than the cost of P. Bottom
    left, Before: the Router installs P, one slot over each of four DP ranks (Coder on DP rank 0, Executor and Orchestrator on DP
    rank 1, FileSurfer on DP ranks 2 and 3), and the DP ranks hold their agents' KV blocks; an arrow leads from it up to the Monitor. Bottom right, After: an arrow
    labelled install P' leads from the Cost Model to the Router, which installs P', in which Executor, outlined in green in both
    placements, joins Coder on DP rank 0; a thick arrow labelled prefix KV migration copies Executor's blocks from DP rank 1 to DP
    rank 0.}
  \label{fig:design-monitor}
\end{figure}

\subsubsection{DP Router}
\label{sec:design-router}

The DP Router selects a placement based on predicted cost
and applies it to individual call-routing decisions.

\paragraph{Placement search.}
\label{sec:design-search}
The Router searches for a placement that minimizes the sum of
call execution costs across all \grps{} in the serving system:
\[
    P^\ast=\arg\min_P\operatorname{Cost}(P\mid\Phi).
\]
To evaluate each candidate, it initializes $T_k$ and $R_k$ and
updates cache retention, missed prefill, step time, and running
KV occupancy through fixed-point iteration until convergence.
One iteration is detailed in Appendix~\ref{sec:app-search}.

Each agent can be assigned any nonempty subset of ranks,
giving $(2^{|\mathcal K|}-1)^{|\mathcal A|}$ candidates.
When the candidate space is small, the Router evaluates all
placements, merging those that differ only in the numbering
of identical ranks.
Otherwise, it performs local search from multiple initial placements.
At each search step, the Router changes one agent's assigned
rank set to obtain the largest cost reduction.
After the search, it routes calls according to the lowest-cost
placement found.

\paragraph{Routing calls.}
The Router identifies the agent and task from each call's prompt
and routes within the selected placement's eligible rank set $S_a$.
The first call of an agent--task pair goes to the rank with the
least KV held by executing calls, and the pair is bound to it.
A subsequent call returns to the bound rank if its reusable prefix
is at least $B$ tokens longer than the agent's system-prompt prefix
reusable on another rank.
Otherwise, the Router selects the rank in $S_a$ with the least
KV held by executing calls.
Routing thus preserves cache affinity when it saves at least one
prefill chunk and prioritizes KV headroom otherwise.

\subsubsection{Runtime Monitor}
\label{sec:design-adaptation}

The Runtime Monitor updates placements as task load and agent
behavior change (\Cref{fig:design-monitor}).
It periodically refreshes call rates, prompt and output lengths,
and reuse curves from recent call observations and reevaluates
candidate placements.
Expert-selection statistics and the hardware profile remain unchanged.
\begin{figure*}[t]
  \centering
  \includegraphics{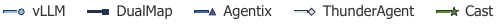}\\
  \vspace{-2.3pt}
  \hspace*{13.7bp}\subfigure[Mean call latency]{\hspace*{-13.7bp}\includegraphics{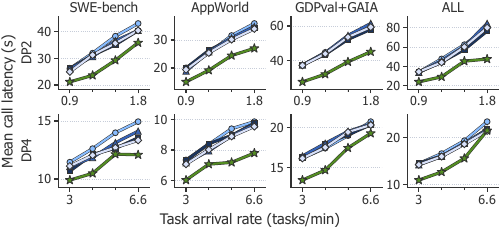}\hspace*{13.7bp}\label{fig:eval-main-a}}\hspace*{-13.7bp}\null\hfill
  \hspace*{11.3bp}\subfigure[Mean E2E JCT]{\hspace*{-11.3bp}\includegraphics{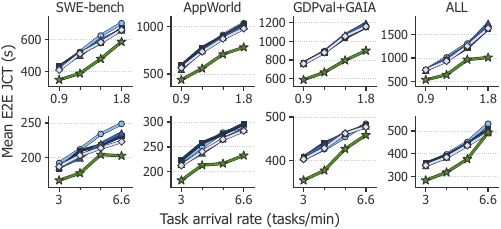}\hspace*{11.3bp}\label{fig:eval-main-b}}\hspace*{-11.3bp}\null
\caption{Overall performance: mean call latency and mean E2E JCT.}
  \Description{Mean call latency and mean end-to-end task completion time of different LLM serving systems across workloads and request rates on two GPU testbeds. Two blocks of line charts, (a) mean call latency and (b) mean end-to-end task completion time, each with two rows
    (A6000, PRO 6000) and four dataset columns against the request rate in tasks per minute: Cast in green, Agentix in blue, vLLM
    in light blue, DualMap in dark blue and ThunderAgent in pale blue. On A6000 Cast's mean call latency is 11 to 44 percent below
    Agentix's at every point and its mean task completion time 11 to 42 percent below; against vLLM and DualMap its mean call latency
    is 11 to 40 percent lower and its task completion time 12 to 39 percent lower. On PRO 6000 Cast's mean call latency is 1 to 23
    percent below Agentix's at every point and its mean task completion time 1 to 19 percent below; against vLLM and DualMap they are 1 to
    25 and 3 to 22 percent lower. Against ThunderAgent Cast's mean call latency is 11 to 40 percent lower on A6000 and up to 23
    percent lower on PRO 6000, and its task completion time 11 to 38 and up to 19 percent lower.}
  \label{fig:eval-main}
\end{figure*}

\paragraph{Overload penalty.}
The step-time estimate (\Cref{sec:design-step-model}) assumes
that each rank can process its incoming prefill demand. However,
placements that concentrate load on a rank may exceed
this capacity.
Runtime evaluation adds the waiting incurred by maintaining
such a candidate until the next reevaluation to its execution cost.

The Monitor estimates each rank's processing capacity from
the time to process a full chunk of $B$ prefill tokens.
It approximates mean waiting time from the degree of overload
and the reevaluation interval, then weights it by the call rate
to obtain the penalty $Q_{ak}$.
Runtime evaluation applies this penalty as follows:
\begin{equation}
    \operatorname{Cost}_{\mathrm{rt}}(P\mid\Phi)
    =
    \sum_{k\in\mathcal K}
    \sum_{a\in\mathcal A_k}
    \left(D_{ak}T_k+Q_{ak}\right).
\end{equation}
This penalty discourages load concentration beyond processing
capacity and vanishes when there is no overload.
Detailed calculations are provided in Appendix~\ref{sec:app-overload}.

\paragraph{Applying placement changes.}
The runtime changes placement when predicted cost decreases
by at least 5\% relative to the current placement, favoring
fewer agent moves among candidates with similar costs.
For each ongoing task, an agent retains its current rank
if eligible to preserve cache affinity.
Otherwise, \sys{} proactively migrates the chain's live prefix
KV to a new eligible rank in the background during the
inter-call gap and rebinds the chain before the next call
arrives, removing transfer overhead from TTFT.

\subsubsection{Prefix Cache Garbage Collector}
\label{sec:design-gc}

The MAS framework can identify prefixes that will no longer be
reused when a task terminates or an agent starts a new ReAct loop~\cite{yao2023react} without retaining the previous
context.
\sys{} provides an interface for the framework to report these
release signals, allowing the Prefix Cache Garbage Collector (GC)
to reclaim the associated KV blocks before LRU eviction.

Prefix Cache GC maintains a mapping from KV block IDs to the agent--task pairs
and calls that reference them.
Upon a release signal, it removes the corresponding references
and asks the appropriate DP rank's KV cache manager to reclaim
blocks with no remaining references.
This frees capacity for prefixes that remain reusable.

\subsection{Implementation}
\label{sec:implementation}
We implement \sys{} atop vLLM v0.13.0~\cite{kwon2023efficient}
with approximately 6,000 lines of Python, extending its router
and KV cache manager.
All \sys{} components run on the CPU. Placement evaluation
and profile updates run asynchronously to engine steps.
Appendix~\ref{sec:appendix-overhead} analyzes their overhead.

\section{Evaluation}
\label{sec:evaluation}

\subsection{Experimental Setup}
\label{subsec:eval-setup}
\begin{figure}[t]
  \centering
  \subcapcentertrue\exhyphenpenalty=0 \finalhyphendemerits=0
  \includegraphics{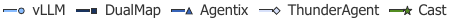}\\
  \vspace{-2.8pt}
  \hspace*{10.7bp}\subfigure[P99 call~latency]{\hspace*{-10.7bp}\includegraphics{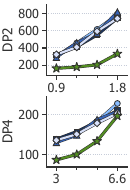}\hspace*{10.7bp}\label{fig:eval-main-all-a}}\hspace*{-10.7bp}\null\hfill
  \hspace*{7.4bp}\subfigure[P99 E2E~JCT]{\hspace*{-7.4bp}\includegraphics{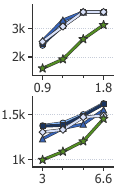}\hspace*{7.4bp}\label{fig:eval-main-all-b}}\hspace*{-7.4bp}\null\hfill
  \hspace*{5.0bp}\subfigure[Prefix-cache hit~rate]{\hspace*{-5.0bp}\includegraphics{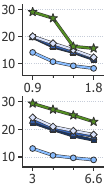}\hspace*{5.0bp}\label{fig:eval-main-all-c}}\hspace*{-5.0bp}\null\hfill
  \hspace*{6.7bp}\subfigure[TPOT]{\hspace*{-6.7bp}\includegraphics{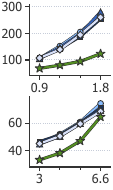}\hspace*{6.7bp}\label{fig:eval-main-all-d}}\hspace*{-6.7bp}\null
\caption{Tail latency, prefix-cache hit rate, and TPOT on ALL. Top: DP2~(4$\times$A6000), bottom:
DP4~(4$\times$PRO~6000). Latency and JCT are in s, hit rate in \%, and TPOT in ms.}
  \Description{P99 call latency, prefix-cache hit rate, and TPOT on ALL across request rates on two GPU testbeds (top: A6000, bottom: RTX PRO 6000). Appendix~\ref{sec:appendix-main} reports every workload. Four columns of line charts, (a) P99 call latency, (b) P99 E2E JCT, (c) prefix-cache hit rate, and (d) TPOT, each with A6000 on top
    and RTX PRO 6000 below, on the ALL workload against the request rate in tasks per minute, for vLLM, DualMap, Agentix,
    ThunderAgent, and Cast. On A6000 Cast's P99 call latency is 163 to 332 seconds while the baselines' rises from 292 to 323
    seconds at 0.9 tasks per minute to 740 to 815 at 1.8; its P99 E2E JCT is 1,598 to 3,140 seconds against the baselines' 2,411
    to 3,600 (the task timeout at 1.8); its prefix-cache hit rate is 29.0, 26.7, 16.3, and 15.6 percent against
    the baselines' 8.2 to 20.0; its TPOT is 68 to 123 milliseconds
    against 105 to 280. On RTX PRO 6000 Cast's P99 is 87 to 196 seconds against 130 to 227, its P99 E2E JCT 997 to 1,454 seconds against 1,231 to
    1,624, its hit rate 22.8 to 29.4 percent
    against 9.0 to 24.3, and its TPOT 33 to 65 milliseconds against 45 to 74.}
  \label{fig:eval-main-all}
\end{figure}

\paragraph{Workloads.}
We build AutoGen~\cite{wu2023autogen} workflows for
SWE-bench~\cite{jimenez2024swebench}, AppWorld~\cite{trivedi2024appworld},
GDPval~\cite{patwardhan2026gdpval}, and GAIA~\cite{mialon2024gaia}.
Agents and workload statistics are listed in
Appendix~\ref{sec:appendix-workflow-agents}.
We evaluate SWE-bench, AppWorld, GDPval+GAIA, and all four combined (ALL).
To control variation in model responses and tool results,
we replay traces recorded for each workflow and model,
issuing each task's next call
after the previous response and recorded tool time.

\paragraph{Models and hardware.}
We use Qwen3-30B-A3B~\cite{yang2025qwen3} for the main experiments.
On 4$\times$RTX A6000, two replicas each use EP across two GPUs
(DP2). On 4$\times$RTX PRO 6000, one replica per GPU gives
four DP ranks (DP4).
Appendix~\ref{sec:appendix-additional} extends the evaluation to
GLM-4.7-Flash~\cite{zeng2025glm}, gpt-oss-20b~\cite{agarwal2025gpt},
and eight DP ranks on 8$\times$RTX PRO 6000 (DP8).

\paragraph{Baselines.}
We compare against vLLM's least-loaded DP routing~\cite{kwon2023efficient},
DualMap's cache-affinity and load-based routing~\cite{yuan2026dualmap},
Agentix's cache-affinity routing and program-aware
scheduling~\cite{luo2026agentix},
and ThunderAgent's program pausing and reassignment under
KV memory pressure~\cite{kang2026thunderagent}.
Details appear in
Appendix~\ref{sec:appendix-baseline-impl}.

\paragraph{Metrics.}
We report the mean and P99 of call latency and end-to-end
job (task) completion time (E2E JCT) as our primary metrics.
We also report prefix-cache hit rate, the fraction of prompt
tokens served from cache, and TPOT, total decoding time
divided by total decoded tokens.
\subsection{Overall Performance}
\label{subsec:eval-main}

\paragraph{Latency.}
We evaluate \grp{} composition across individual and mixed
workflows (\Cref{fig:eval-main,fig:eval-main-all}).
\sys{} achieves lower mean call latency than the baselines,
reducing latency by 11--44\% on DP2 and 1--23\% on DP4
relative to Agentix's cache-affinity routing.
Mean E2E JCT and P99 call latency also decrease.
Preserving long-distance prefix reuse and reducing
prefill--decode interference for long-output calls yield
larger relative reductions in P99 than in mean call latency.
These gains persist across input:output ratios
(Appendix~\ref{sec:appendix-io-ratio}).

\paragraph{Prefix reuse and decode performance.}
We compare prefix-cache hit rates and TPOT to examine the
reuse and decode improvements accompanying lower latency
(\Cref{fig:eval-main-all}).
\sys{} achieves higher prefix-cache hit rates and lower TPOT
than the baselines at most task arrival rates.
TPOT decreases by 21--56\% on DP2 and
6--29\% on DP4 across baseline comparisons.
These results indicate that \grp{} composition improves both
prefix retention and co-located calls' decode performance.
P99 call latency, P99 E2E JCT, prefix-cache hit rate, and TPOT
for every workload appear in Appendix~\ref{sec:appendix-main}.

\paragraph{Limitation.}
At high loads where the system saturates, running KV occupies
most of the cache capacity and prefixes with long reuse distances
can no longer be retained.
Using the processing capacity of every DP rank then matters more
than separating prefill-heavy and long-output agents. Consequently,
the additional gains from \grp{} separation shrink.
The overload penalty of the runtime (\Cref{sec:design-adaptation})
discourages such concentration of load.

\subsection{Effects of \Grp{} Composition}
\label{subsec:eval-mechanism}

\begin{figure}[t]
  \centering
  \includegraphics{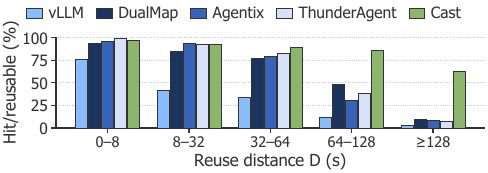}
  \caption{Hit/reusable by reuse distance on ALL with DP2~(4$\times$A6000) at 1.2 tasks/min.}
  \Description{Fraction of reusable prefix tokens hit by reuse distance on ALL. Grouped bars over five reuse-distance bins for vLLM, DualMap, Agentix, ThunderAgent, and Cast. Within 8
    seconds every system but vLLM hits 93 to 99 percent and vLLM 76 percent. Beyond 128 seconds Cast hits 62 percent
    while DualMap, Agentix, ThunderAgent and vLLM hit 9, 8, 8 and 3 percent; between 64 and 128 seconds Cast hits 86
    percent and the others 12 to 49. Between 8 and 64 seconds Cast hits 89 to 93 percent, DualMap 77 to 85, Agentix 80 to
    93, ThunderAgent 82 to 93 and vLLM 34 to 42.}
  \label{fig:eval-hit-by-distance}
\end{figure}

\begin{figure}[t]
  \centering
  \includegraphics{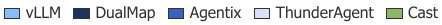}\\
  \vspace{-1.5pt}
  \hspace*{11.3bp}\subfigure[Steps by prefill in progress]{\hspace*{-11.3bp}\includegraphics{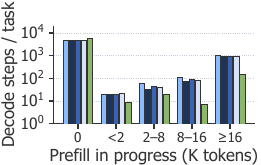}\hspace*{11.3bp}\label{fig:eval-decode-exposure-a}}\hspace*{-11.3bp}\null\hfill
  \hspace*{16.6bp}\subfigure[Decode time]{\hspace*{-16.6bp}\includegraphics{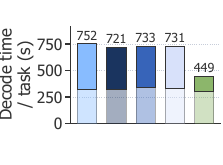}\hspace*{16.6bp}\label{fig:eval-decode-exposure-b}}\hspace*{-16.6bp}\null
\caption{Prefill--decode interference on ALL at 1.2 tasks/min
on DP2~(4$\times$A6000).
(a) Decode steps per task by missed prompt length of calls
being prefilled on the same rank.
(b) Decode time per task without (light) and with (dark) prefill.}
  \Description{Prefill--decode interference on ALL. (a) Decode steps per task by concurrent prefill token count. (b) Decode time per task without (light) and with (dark) concurrent prefill. (a) Grouped bars on a log axis over five bins of co-batched prefill for vLLM, DualMap, Agentix, ThunderAgent, and
    Cast; all five run 4,659 to 5,723 decode steps per task without prefill, but at 16K or more prefill tokens vLLM runs 1,063
    steps per task, DualMap 929, Agentix 931, ThunderAgent 921, and Cast 145. (b) Decode time per task is 752 seconds for vLLM,
    721 for DualMap, 733 for Agentix, 731 for ThunderAgent, and 449 for Cast, of which steps with prefill take 425, 395, 394,
    404, and 143 seconds.}
  \label{fig:eval-decode-exposure}
\end{figure}

\begin{figure}[t]
  \centering
  \includegraphics{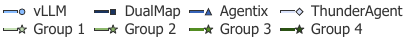}\\
  \vspace{-4.1pt}
  \hspace*{10.4bp}\subfigure[Active expert union]{\hspace*{-10.4bp}\includegraphics{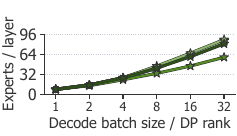}\hspace*{10.4bp}\label{fig:eval-expert-tpot-a}}\hspace*{-10.4bp}\null\hfill
  \hspace*{11.6bp}\subfigure[Expert kernel speedup]{\hspace*{-11.6bp}\includegraphics{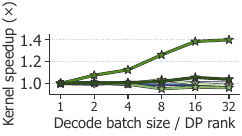}\hspace*{11.6bp}\label{fig:eval-expert-tpot-b}}\hspace*{-11.6bp}\null
\caption{Expert locality on ALL at 4.2 tasks/min on
DP4~(4$\times$PRO~6000).}
  \Description{Active expert union per layer and fused MoE kernel time versus decode batch size on ALL. Two line charts against the decode batch size per DP rank on a log scale: vLLM, DualMap, Agentix and ThunderAgent, and Cast's
    four DP ranks, Group 1 to 4 in four greens from light to dark, from 1 to 32 requests. (a) Active experts per layer rise from 8
    at one request to 84 at 32 for the four baselines, whose lines overlap, to 86 for Group 1 and 87 for Group 2, and to 81 for
    Group 4 and 59 for Group 3. (b) Speedup of the fused MoE kernel per decode step over the baselines' mean kernel time at the
    same batch size: the four baselines stay within 1 percent of 1; from 4 requests on, Group 3 rises from 1.12 to 1.40 at 32
    and Group 4 stays at 1.01 to 1.06, while Group 1 runs at 0.98 to 1.03 and Group 2 at 0.95 to 0.99.}
  \label{fig:eval-expert-tpot}
\end{figure}

\paragraph{Prefix retention.}
\Cref{fig:eval-hit-by-distance} measures the fraction of reusable
tokens that hit the cache (hit/reusable).
Cache affinity preserves most reuse at short reuse distances.
Beyond 128\,s, however, this fraction falls to 8\% under Agentix
while \sys{} retains 62\%, preserving more long-distance reuse.

\paragraph{Prefill--decode interference.}
To examine how \grp{} composition changes decoding's exposure
to prefill, we measure decode steps with concurrent prefill
(\Cref{fig:eval-decode-exposure}).
Although all five systems execute the same number of decode
steps per task, \sys{} reduces the decode steps that overlap a
prefill of at least 16K missed prompt tokens from 931 per task
under Agentix to 145, and the cumulative time spent decoding
alongside prefill from 394\,s to 143\,s per task.
Thus, \grp{} composition reduces the frequency and duration
of decoding's exposure to prefill interference.

\paragraph{Expert overlap.}
To examine how \grp{} composition affects expert execution,
we compare expert union sizes and kernel times at matched
decode batch sizes (\Cref{fig:eval-expert-tpot}).
A \grp{} containing fewer agents achieves up to
1.40$\times$ kernel speedup, while others show little
improvement or slight slowdowns.
The benefit of expert overlap is consistent with
ELDR~\cite{choi2026eldr}, while prefix retention and reduced
prefill--decode interference contribute more to our overall gains.
These results motivate weighing expert-read savings together
with prefix retention and prefill--decode interference.
Complete results for all three analyses appear in
Appendix~\ref{sec:appendix-mechanisms}.

\subsection{Runtime Adaptation}
\label{subsec:eval-dynamic}

\begin{figure}[t]
  \centering
  \includegraphics{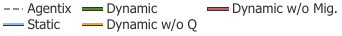}\\
  \vspace{-1.5pt}
  \hspace*{11.5bp}\subfigure[Load: call latency]{\hspace*{-11.5bp}\includegraphics{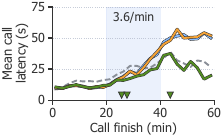}\hspace*{11.5bp}\label{fig:eval-dynamic-a}}\hspace*{-11.5bp}\null\hfill
  \hspace*{13.0bp}\subfigure[Load: E2E JCT]{\hspace*{-13.0bp}\includegraphics{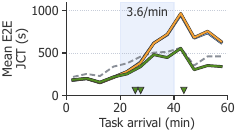}\hspace*{13.0bp}\label{fig:eval-dynamic-b}}\hspace*{-13.0bp}\null\\
  \hspace*{11.5bp}\subfigure[Stats shift: call latency]{\hspace*{-11.5bp}\includegraphics{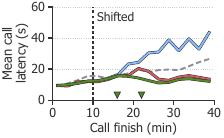}\hspace*{11.5bp}\label{fig:eval-dynamic-c}}\hspace*{-11.5bp}\null\hfill
  \hspace*{12.0bp}\subfigure[Stats shift: E2E JCT]{\hspace*{-12.0bp}\includegraphics{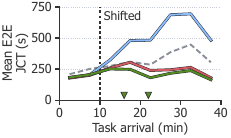}\hspace*{12.0bp}\label{fig:eval-dynamic-d}}\hspace*{-12.0bp}\null
  \caption{SWE-bench on DP2~(2$\times$PRO~6000): mean call latency (2.5-min window) and mean E2E JCT (5-min window) under load shift (2.4$\rightarrow$3.6$\rightarrow$2.4 tasks/min) and agent statistics shift (2.4 tasks/min). Triangles mark placement updates. No migration occurs in (a--b) (same as \textit{w/o~Mig.}), and $Q{=}0$ in (c--d) (same as \textit{w/o~Q}).}
  \Description{Two-by-two grid showing mean call latency (2.5-min finish window) and mean E2E JCT (5-min arrival window) under load shift (top row) and agent statistics shift (bottom row).}
  \label{fig:eval-dynamic}
\end{figure}

\sys{} adapts \agroups{} to changes in serving load and shifts in
agent statistics (\Cref{fig:eval-dynamic}).
Under load shifts, updating placements with refreshed profiles and
the overload penalty $Q$ reduces mean call latency by 19.2\% over
Agentix, outperforming both \textit{Static} and
\textit{Dynamic w/o $Q$}.
Under statistics shifts, reevaluating placements from refreshed
profiles lowers post-shift mean call latency by 35.6\% over Agentix.
Compared with \textit{Dynamic w/o Mig.}, proactive KV migration
reduces transition-window latency by 30.5\% and E2E JCT by 9.8\%.
Appendix~\ref{sec:appendix-kv-migration} details proactive KV migration.
\subsection{Prefix Cache Garbage Collection}
\label{subsec:eval-gc}

\begin{figure}[t]
  \centering
  \includegraphics{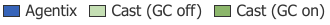}\\
  \vspace{-2.5pt}
  \hspace*{12.3bp}\subfigure[Hit/reusable by reuse distance]{\hspace*{-12.3bp}\includegraphics{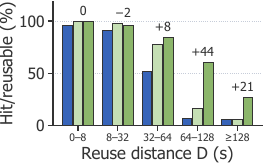}\hspace*{12.3bp}\label{fig:eval-harness-gc-a}}\hspace*{-12.3bp}\null\hfill
  \hspace*{10.2bp}\subfigure[Latency and hit rate]{\hspace*{-10.2bp}\includegraphics{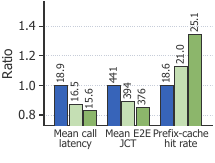}\hspace*{10.2bp}\label{fig:eval-harness-gc-b}}\hspace*{-10.2bp}\null
  \caption{Prefix Cache GC on/off on ALL at 5.4 tasks/min on DP4~(4$\times$PRO~6000).}
  \Description{Two bar charts of Agentix and of Cast with Prefix Cache GC off and on, on ALL at 5.4 tasks/min. (a) Three bars per
    reuse-distance bin, Cast's GC-on minus GC-off difference in points above each group: below 8 seconds Agentix hits 95.4 percent
    of the reusable tokens and Cast 99.7; between 8 and 32 seconds Agentix hits 91.1 percent, Cast 98.1 without GC and 95.7 with
    it; between 32 and 64 seconds 52.0, 77.2, and 84.7 percent; between 64 and 128 seconds 7.2, 16.8, and 60.4 percent; beyond 128
    seconds 6.1, 6.2, and 27.3 percent. (b) Nine bars, three for each of mean call latency, mean E2E JCT, and prefix-cache hit
    rate, relative to Agentix with each value above its bar: mean call latency 18.9, 16.5, and 15.6 seconds (0.88 and 0.83 of
    Agentix's), mean E2E JCT 441, 394, and 376 seconds (0.89 and 0.85), and the prefix-cache hit rate 18.6, 21.0, and 25.1 percent
    (1.13 and 1.35).}
  \label{fig:eval-harness-gc}
\end{figure}

With placement and runtime adaptation held the same, Prefix Cache GC
preserves more long-distance reuse, raising hit/reusable beyond 128\,s
from 6.2\% to 27.3\% (\Cref{fig:eval-harness-gc}).
The prefix-cache hit rate increases from 21.0\% to 25.1\%,
while mean call latency and mean E2E JCT decrease by
5.3\% and 4.5\%, respectively.
Results for every dataset appear in Appendix~\ref{sec:appendix-gc}.

\subsection{Integration with KV Offloading}
\label{subsec:eval-kvflow}

\begin{figure}[t]
  \centering
  \includegraphics{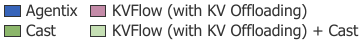}\\
  \vspace{-2.3pt}
  \hspace*{17.7bp}\subfigure[Mean call latency]{\hspace*{-17.7bp}\includegraphics{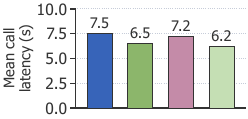}\hspace*{17.7bp}\label{fig:eval-kvflow-a}}\hspace*{-17.7bp}\null\hfill
  \hspace*{12.3bp}\subfigure[Mean E2E JCT]{\hspace*{-12.3bp}\includegraphics{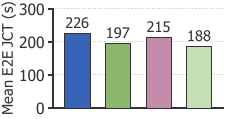}\hspace*{12.3bp}\label{fig:eval-kvflow-b}}\hspace*{-12.3bp}\null
\caption{KV offloading on AppWorld with DP4~(4$\times$PRO~6000) at 4.2 tasks/min. KVFlow + \sys{} ports \sys{} to KVFlow's SGLang servers.}
  \Description{Two bar charts with four bars each, Agentix, Cast, KVFlow with KV offloading, and KVFlow with KV offloading on
    Cast's placement: mean call latency 7.5, 6.5, 7.2, and 6.2 seconds; mean E2E JCT 226, 197, 215, and 188 seconds.}
  \label{fig:eval-kvflow}
\end{figure}

We apply \sys{}'s placement to KVFlow~\cite{pan2026kvflow}
to evaluate whether \grp{} composition complements KV offloading
(\Cref{fig:eval-kvflow}).
By accounting for both prefix reuse and prefill--decode interference,
\sys{} achieves a prefix-cache hit rate of 28.4\% without offloading, compared with 29.3\% for KVFlow with offloading,
while achieving lower mean call latency and mean E2E JCT.
Applying its placement to KVFlow further improves both latency
metrics and increases the prefix-cache hit rate from 29.3\% to 31.0\%.
These results suggest that \grp{} composition can achieve
some of the benefits targeted by offloading and remains
effective when offloading provides additional capacity
for prefix reuse.

\section{Related Work}

\paragraph{Cache-aware routing and agentic serving.}
Preble, Mooncake, and DualMap balance cache affinity
and load~\cite{srivatsa2025preble,qin2026mooncake,yuan2026dualmap}.
Parrot exposes inter-request dependencies through semantic
variables~\cite{lin2024parrot}, while Agentix and ThunderAgent
use program structure and execution state for scheduling
and routing~\cite{luo2026agentix,kang2026thunderagent}.
KVFlow guides KV eviction and prefetching by workflow
order~\cite{pan2026kvflow}.
These systems do not explicitly account for the effects of
resource sharing among role-specialized agents in MAS.
\sys{} uses agent locality to determine which agents share resources.
This placement complements existing routing, scheduling,
and cache-management mechanisms.

\paragraph{Expert locality and prefill--decode disaggregation.}
Lynx modifies expert selections, METRO routes tokens across expert
replicas, and ELDR groups requests with similar expert signatures
on decode workers~\cite{gupta2024lynx,yu2025efficient,choi2026eldr}.
DistServe and Splitwise separate prefill and decode resources,
while ExpertPlex separates attention yet shares
experts~\cite{zhong2024distserve,patel2024splitwise,wu2026expertplex}.
\sys{} weighs expert locality and prefill--decode interference
alongside placement-dependent prefix retention and demand.
PD disaggregation provides no latency benefit in our four-GPU
configurations (Appendix~\ref{sec:appendix-pd}), though it may benefit
larger clusters with sufficient resources for both phases.
\sys{} could extend to separate prefill and decode \agroups{}
based on prefix reuse and expert overlap.

\section{Conclusion}
\sys{} uses agent locality to form serving-level \agroups{}, comparing their
prefix retention, missed-prefill demand, and shared execution cost
and adapting placement as workloads change.
Across diverse MAS workloads, \sys{} reduces call latency
and E2E JCT.

\bibliography{cast_refs}
\bibliographystyle{mlsys2024}

\clearpage
\appendix
\renewcommand{\theHfigure}{\thesection.\arabic{figure}}
\renewcommand{\theHtable}{\thesection.\arabic{table}}
\renewcommand{\theHequation}{\thesection.\arabic{equation}}
\section{Agent Placement Cost Model Calculations}
\label{sec:appendix-equations}
\setcounter{equation}{0}
\renewcommand{\theequation}{A.\arabic{equation}}
\setcounter{table}{0}
\renewcommand{\thetable}{A.\arabic{table}}

\Cref{sec:design-placement} defines the quantities that the Agent
Placement Cost Model compares and why each depends on placement.
This appendix details the computation of each quantity from the agent and
hardware profiles.
\Cref{sec:app-token-demand} computes the token demand $D_{ak}$ of
\Cref{eq:design-token-demand} and \Cref{sec:app-step} the engine
step time $T_k$ of \Cref{eq:design-step-time}.
\Cref{sec:app-search} iterates the two to a fixed point, and
\Cref{sec:app-overload} adds the overload penalty that runtime
reevaluation uses.
\Cref{tab:app-constants,tab:app-derived} summarize the inputs and
the derived quantities.

\begin{table}[!h]
  \caption{Placement notation and model parameters.}
  \label{tab:app-constants}
  \centering
  \small
  \begin{tabular}{@{}l@{\hspace{8pt}}p{2.55in}@{}}
    \hline
    \multicolumn{2}{@{}l}{\textit{Placement}}\\
    $\mathcal K$, $k$ & \Agroups{}, one per DP rank\\
    $\mathcal A$, $a$ & Agents\\
    $S_a$ & Eligible \grps{} of agent $a$, $S_a=P(a)\subseteq\mathcal K$\\
    $\mathcal A_k$ & Agents of \grp{} $k$, $\{a\in\mathcal A:k\in S_a\}$\\
    \hline
    \multicolumn{2}{@{}l}{\textit{Agent profile}}\\
    $\lambda_a$ & Task arrival rate of $a$'s workflow\\
    $n_a$ & Mean number of calls per task\\
    $P_a$, $O_a$ & Mean prompt and output length (tokens)\\
    $H_a(t)$ & Reuse curve: prompt tokens per call reusable if cached
      prefixes survive for time $t$ \eqref{eq:app-reuse-curve}\\
    $g_a$ & Fraction of calls whose context is not continued
      (released by the Prefix Cache GC)\\
    $p_{a,\ell,e}$ & Fraction of $a$'s tokens selecting expert $e$ at
      layer $\ell$\\
    \hline
    \multicolumn{2}{@{}l}{\textit{Hardware profile}}\\
    $M_k$ & KV capacity of rank $k$ (tokens)\\
    $t_{\mathrm{wt}}$ & Reference time to read all expert weights\\
    $c_{\mathrm{KV}}$ & Read cost per KV token\\
    $c_{\mathrm{dec}}$ & Computation cost per decode token\\
    $c_{\mathrm{pre}}$ & Additional computation time per prefill token\\
    $E_\ell$ & Number of experts at layer $\ell$\\
    \hline
    \multicolumn{2}{@{}l}{\textit{Scheduler and runtime}}\\
    $B$ & Prefill chunk budget (tokens per step)\\
    $H$ & Placement reevaluation interval\\
    \hline
  \end{tabular}
\end{table}

\begin{table}[!h]
  \caption{Derived quantities of the cost model.}
  \label{tab:app-derived}
  \centering
  \small
  \begin{tabular}{@{}l@{\hspace{8pt}}p{2.4in}@{}}
    \hline
    $\operatorname{Cost}(P\mid\Phi)$ & Placement cost (\ref{eq:design-objective}),
      including overload penalty \eqref{eq:app-runtime-cost}\\
    $D_{ak}$ & Token demand, call-steps per unit time (\ref{eq:design-token-demand})\\
    $r_{ak}$ & Call rate of agent $a$ on \grp{} $k$ \eqref{eq:app-rate}\\
    $m_{ak}$ & Missed prompt tokens per call (\ref{eq:design-missed-prefill})\\
    $\tau_k$ & Retention time of an unused prefix (\ref{eq:design-retention})\\
    $R_k$ & KV held by running calls \eqref{eq:app-occupancy}\\
    $L_k(\mathcal A_k)$ & KV turnover rate \eqref{eq:app-turnover}\\
    $\Gamma_k$ & KV reclamation rate before eviction \eqref{eq:app-reclaim}\\
    $T_k$ & Engine step time (\ref{eq:design-step-time})\\
    $t_k^{\mathrm{dec}}$ & Decode-only step time (\ref{eq:design-baseline-step})\\
    $N_k^{\mathrm{dec}}$, $\pi_{ak}$ & Decode tokens per step and agent $a$'s
      share of them \eqref{eq:app-batch}\\
    $U_{k,\ell}$ & Union of experts selected by the decode batch at layer
      $\ell$ \eqref{eq:app-union}\\
    $\alpha_k$ & Fraction of expert weights read per step \eqref{eq:app-alpha}\\
    $t_{\mathrm{run}}(\mathcal A_k)$ & KV-read and decode-computation time
      per step \eqref{eq:app-run}\\
    $F_k$ & Missed prompt tokens arriving per unit time \eqref{eq:app-prefill-demand}\\
    $\rho_k$ & Prefill load ratio \eqref{eq:app-prefill-load}\\
    $Q_{ak}$ & Overload penalty \eqref{eq:app-overload-penalty}\\
    \hline
  \end{tabular}
\end{table}

\subsection{Token Demand}
\label{sec:app-token-demand}

Token demand $D_{ak}$, the number of prefill and decode steps
required per unit time by agent $a$'s calls on \grp{} $k$, is
defined in \Cref{eq:design-token-demand} as
\[
    D_{ak}
    =
    \underbrace{r_{ak}}_{\text{Call rate}}
    \Big(
    \underbrace{m_{ak}/B}_{\text{Prefill steps per call}}
    +
    \underbrace{O_a}_{\text{Decode steps per call}}
    \Big).
\]
The output length $O_a$ is profiled and the chunk budget $B$ is a
scheduler setting. Therefore, the model computes the two placement-dependent
terms: the call rate $r_{ak}$, which depends on how many \grps{}
share the agent, and the missed prefill
$m_{ak}=P_a-H_a(\tau_k)$ (\Cref{eq:design-missed-prefill}), which
depends on the retention time
$\tau_k=(M_k-R_k)/L_k(\mathcal A_k)$ (\Cref{eq:design-retention}).
The following paragraphs compute $r_{ak}$, the reuse curve $H_a$
from which $m_{ak}$ is read, and then the two terms of
$\tau_k$: the KV held by running calls $R_k$ and the KV turnover
rate $L_k(\mathcal A_k)$.
With $\tau_k$ in hand, $m_{ak}$ and $D_{ak}$ follow from the
equations above.

\paragraph{Call rate.}
The call rate is the rate at which agent $a$'s calls arrive at
\grp{} $k$.
The Router binds each new agent--task pair to one rank of $S_a$ by
KV headroom (\Cref{sec:design-router}). In expectation, the pairs
spread evenly over the eligible ranks and the model divides the
agent's total call rate, $\lambda_a n_a$, by their number:
\begin{equation}
    r_{ak}=\lambda_a n_a/|S_a|.
    \label{eq:app-rate}
\end{equation}
Therefore, replicating an agent on more \grps{} lowers its call rate
on each one, which lowers both its token demand there and the KV
traffic it imposes on the \grp{}'s cache.

\paragraph{Reuse curve.}
The profiler builds $H_a(t)$ by matching prefixes at 16-token
block boundaries between agent $a$'s calls in arrival order.
For each call $c$, $h_c^{\mathrm{tmpl}}$ is the template prefix
(system prompt and tool schemas) shared with the agent's previous
call, and $h_c^{\mathrm{chain}}$ is the additional prefix shared
with its previous call in the same task, including that call's output.
The reuse interval $\Delta_c$ runs from the previous same-task
call's completion to $c$'s arrival, including intervening tool
execution and other agents' calls.
Averaging over all profiled calls $\mathcal C_a$ gives
\begin{equation}
    H_a(t)
    =
    \frac{1}{|\mathcal C_a|}
    \sum_{c\in\mathcal C_a}
    \left(
    h_c^{\mathrm{tmpl}}
    +
    h_c^{\mathrm{chain}}\mathbf{1}[\Delta_c\le t]
    \right).
    \label{eq:app-reuse-curve}
\end{equation}
Each task's first call has no chain part.
The template part is assumed to remain cached through frequent reuse.
Since $\Delta_c$ includes other calls' latency, $H_a$ shifts with load.
The cost model holds it fixed across candidates, and the Monitor
refreshes it at runtime (\Cref{sec:design-adaptation}).

\paragraph{Running KV.}
\phantomsection\label{sec:app-retention}
$R_k$ is the KV held by calls that are executing on \grp{} $k$,
which is unavailable to cached prefixes.
By Little's law, it is the call rate times the KV each call holds,
integrated over the call's lifetime.
A call takes part in $m_{ak}/B$ prefill steps holding its prompt
$P_a$, and then in $O_a$ decode steps holding $P_a$ plus the output
produced so far, which grows by one token per step and is $O_a/2$ on
average. Each step lasts $T_k$:
\begin{equation}
    R_k
    =
    \sum_{a\in\mathcal A_k}
    \underbrace{r_{ak}T_k}_{\text{Calls per step}}
    \Big[
    \underbrace{\frac{m_{ak}}{B}P_a}_{\text{Prefill steps}}
    +
    \underbrace{O_a\Big(P_a+\frac{O_a}{2}\Big)}_{\text{Decode steps}}
    \Big].
    \label{eq:app-occupancy}
\end{equation}
$R_k$ grows with the step time: a slower \grp{} keeps its calls, and
their KV, longer, which is how the step time of \Cref{sec:app-step}
feeds back into retention.

\paragraph{KV turnover.}
$L_k(\mathcal A_k)$ is the rate at which the \grp{}'s calls push an
inactive prefix toward eviction.
An inactive prefix sits in LRU order behind every block touched
after it and is evicted once those blocks fill the capacity
$M_k-R_k$. Thus, the turnover counts the tokens each call moves ahead
of it: the $m_{ak}$ missed prompt tokens it allocates, the
$H_a(\tau_k)$ cached prompt tokens it refreshes to the most recent
end, and the $O_a$ output tokens it allocates, in total
$P_a+O_a$ per call.
The Prefix Cache GC (\Cref{sec:design-gc}) releases part of this KV
before it ages out, which the model subtracts:
\begin{align}
    L_k(\mathcal A_k)
    &=
    \sum_{a\in\mathcal A_k}
    r_{ak}
    \underbrace{(P_a+O_a)}_{\text{Tokens moved ahead}}
    \;-\;
    \underbrace{\Gamma_k}_{\text{Reclaimed by GC}},
    \label{eq:app-turnover}\\
    \Gamma_k
    &=
    \sum_{a\in\mathcal A_k}
    r_{ak}\,g_a
    \underbrace{(m_{ak}+O_a)}_{\text{Tokens freed}},
    \label{eq:app-reclaim}
\end{align}
where $g_a$ is the profiled fraction of the agent's calls whose
context is not continued (the task ends or the agent starts a new
ReAct loop), so that the $m_{ak}+O_a$ tokens such a call allocated
are freed on its release signal instead of through eviction.
Counting refreshed hits as turnover makes $\tau_k$ conservative: a
refresh moves blocks in the LRU order while allocating nothing.

\subsection{Engine Step Time}
\label{sec:app-step}

Engine step time $T_k$, the mean duration of one engine step of
\grp{} $k$, is defined in \Cref{eq:design-step-sum} as
\[
    T_k
    =
    \underbrace{t_k^{\mathrm{dec}}}_{\text{Decode-only step time}}
    +
    \underbrace{t_k^{\mathrm{pre}}}_{\text{Prefill time per step}}.
\]
The decode-only step time depends on the \grp{}'s decode batch,
which sets the expert weights read and the KV and decode tokens
processed. The prefill time per step depends on the missed prompt
tokens the \grp{} must prefill alongside that batch.
The two are computed in turn below.

\paragraph{Decode-only step time.}
$t_k^{\mathrm{dec}}$ is the time to execute the decode batch alone,
given by \Cref{eq:design-baseline-step} as
$t_k^{\mathrm{dec}}=\alpha_k t_{\mathrm{wt}}+t_{\mathrm{run}}(\mathcal A_k)$.
The reference time $t_{\mathrm{wt}}$ is profiled. The model computes
the decode batch, then from it the expert read fraction
$\alpha_k$ and the KV-and-compute time $t_{\mathrm{run}}(\mathcal A_k)$.

\subparagraph{Decode batch.}
The decode batch is the set of decode tokens an engine step
processes. Its size and agent composition determine which experts
the step reads.
By Little's law, the decode tokens in a step are the \grp{}'s
output-token rate times the step time, and agent $a$'s share of
them is its share of that rate:
\begin{equation}
    N_k^{\mathrm{dec}}
    =
    T_k
    \underbrace{\sum_{a\in\mathcal A_k}r_{ak}O_a}_{\text{Output-token rate}},
    \qquad
    \pi_{ak}
    =
    \frac{r_{ak}O_a}{\sum_{b\in\mathcal A_k}r_{bk}O_b}.
    \label{eq:app-batch}
\end{equation}

\subparagraph{Expert read fraction.}
$\alpha_k$ is the fraction of all expert weights that the decode
batch reads.
A step reads the weights of every expert that any token of the
batch selects. For equal-sized experts, the fraction is the
expected size of the selected union $U_{k,\ell}$ summed over layers
and divided by the number of experts:
\begin{equation}
    \alpha_k
    =
    \underbrace{\sum_\ell\mathbb E[|U_{k,\ell}|]}_{\text{Experts read}}
    \Big/\;
    \sum_\ell E_\ell.
    \label{eq:app-alpha}
\end{equation}
The expected union is computed from the profiled selections and
the batch composition.
Since the batch mixes the agents' tokens in proportion to
$\pi_{ak}$, a token of the batch selects expert $e$ at layer $\ell$
with probability
$p_{k,\ell,e}=\sum_{a\in\mathcal A_k}\pi_{ak}\,p_{a,\ell,e}$, and
expert $e$ is read unless none of the $N_k^{\mathrm{dec}}$ tokens
selects it:
\begin{equation}
    \mathbb E[|U_{k,\ell}|]
    =
    \sum_{e=1}^{E_\ell}
    \Big[1-
    \underbrace{\big(1-p_{k,\ell,e}\big)^{N_k^{\mathrm{dec}}}}_{\text{Pr[no token selects $e$]}}
    \Big].
    \label{eq:app-union}
\end{equation}
Agents that select the same experts concentrate $p_{k,\ell,e}$ on
few experts, each almost certainly read, and leave the rest nearly
unread. Agents of different workflows spread $p_{k,\ell,e}$ over
more experts, increasing the number read in a step.
Tokens are treated as independent draws, which ignores the
correlation of routing within a sequence while preserving the ranking
of \grps{} (\Cref{sec:appendix-score}).

\subparagraph{KV reads and decode computation.}
$t_{\mathrm{run}}(\mathcal A_k)$ is the part of the decode-only step
not spent reading expert weights.
It grows with the KV that attention reads each step, which is the
KV held by running calls, and with the number of decode tokens
computed:
\begin{equation}
    t_{\mathrm{run}}(\mathcal A_k)
    =
    \underbrace{c_{\mathrm{KV}}\min(R_k,M_k)}_{\text{KV read time}}
    +
    \underbrace{c_{\mathrm{dec}}N_k^{\mathrm{dec}}}_{\text{Decode compute time}},
    \label{eq:app-run}
\end{equation}
with the hardware-profiled read cost per KV token and computation
cost per decode token. The KV read is capped at the rank's
capacity.

\paragraph{Prefill time per step.}
$t_k^{\mathrm{pre}}$ is the additional time of the prefill tokens
co-batched in the step, $t_k^{\mathrm{pre}}=c_{\mathrm{pre}}F_kT_k$
(\Cref{sec:design-step-model}).
The cost per prefill token $c_{\mathrm{pre}}$ is profiled. The
model computes the missed-prefill arrival rate $F_k$ and then solves
for the step time.

\subparagraph{Missed-prefill arrival rate.}
$F_k$ is the rate at which missed prompt tokens arrive at the
\grp{}, the call rate times the missed prefill per call:
\begin{equation}
    F_k
    =
    \sum_{a\in\mathcal A_k}r_{ak}m_{ak}.
    \label{eq:app-prefill-demand}
\end{equation}

\subparagraph{Prefill slowdown.}
Chunked prefill processes these tokens in the same steps as
decoding.
If the \grp{} keeps up with its arrivals, a step of length $T_k$
carries $F_kT_k$ of them on average, each adding $c_{\mathrm{pre}}$
to the step, giving
$T_k=t_k^{\mathrm{dec}}+c_{\mathrm{pre}}F_kT_k$. Solving for $T_k$
yields
\Cref{eq:design-step-time},
$T_k=t_k^{\mathrm{dec}}/(1-F_kc_{\mathrm{pre}})$.
The derivation assumes at most a chunk of prefill per step,
$F_kT_k\le B$, a bound reached before $F_kc_{\mathrm{pre}}$
reaches 1. Hence, the expression is never used where it would turn
negative.
Beyond this capacity, every step carries a full chunk,
$T_k=t_k^{\mathrm{dec}}+Bc_{\mathrm{pre}}$, and the excess demand
waits. The runtime reflects this waiting through the overload
penalty (\Cref{sec:app-overload}).
\subsection{Evaluating a Placement}
\label{sec:app-search}

The estimates above are coupled: $\tau_k$ needs $R_k$, which needs
$T_k$, while $T_k$ needs $m_{ak}$ and the batch composition, which need
$\tau_k$.
For each candidate placement, the Router iterates the coupled
estimates to a fixed point.
Starting from $R_k=0$ and a decode-only step $T_k=t_{\mathrm{wt}}$,
each round computes
\begin{enumerate*}[label=(\arabic*)]
    \item the retention time $\tau_k$ (\ref{eq:design-retention})
    and the missed prefill $m_{ak}$ (\ref{eq:design-missed-prefill}),
    hence $D_{ak}$ (\ref{eq:design-token-demand}) and $F_k$
    \eqref{eq:app-prefill-demand},
    \item the decode batch \eqref{eq:app-batch}, $\alpha_k$
    \eqref{eq:app-alpha}, and $t_{\mathrm{run}}$ \eqref{eq:app-run},
    hence $t_k^{\mathrm{dec}}$ (\ref{eq:design-baseline-step}) and a
    new $T_k$ (\ref{eq:design-step-time}), and
    \item a new $R_k$ \eqref{eq:app-occupancy}.
\end{enumerate*}
The rounds stop when $T_k$ changes by less than a tolerance. The
candidate's cost is then \Cref{eq:design-objective}, plus the
overload penalty \eqref{eq:app-overload-penalty} at runtime.
The search over candidates is described in \Cref{sec:design-search}.

\subsection{Overload Penalty}
\label{sec:app-overload}

The prefill slowdown assumes that a \grp{} processes its missed
prompt tokens as they arrive.
When demand changes at runtime, a \grp{} may receive more prefill
than it can process. Its queue then grows until the next
reevaluation, and that waiting is not in $D_{ak}T_k$.
The Runtime Monitor (\Cref{sec:design-adaptation}) adds it as a
penalty computed from the prefill load ratio.

\paragraph{Prefill load ratio.}
$\rho_k$ is the \grp{}'s missed-prefill arrival rate over its
prefill capacity.
A step that carries a full chunk of $B$ prefill tokens takes
$t_k^{\mathrm{dec}}+Bc_{\mathrm{pre}}$. Thus, a rank processes at most
$B/(t_k^{\mathrm{dec}}+Bc_{\mathrm{pre}})$ prefill tokens per unit
time:
\begin{equation}
    \rho_k
    =
    F_k
    \Big/
    \underbrace{\frac{B}{t_k^{\mathrm{dec}}+Bc_{\mathrm{pre}}}}_{\text{Prefill capacity}}.
    \label{eq:app-prefill-load}
\end{equation}

\paragraph{Waiting.}
$Q_{ak}$ is the waiting that agent $a$'s calls incur on an
overloaded \grp{} until the next reevaluation.
With no backlog at the reevaluation and a constant excess demand
$\rho_k-1$, the backlog grows linearly over the reevaluation
interval $H$. Thus, a call arriving at a uniformly random time in the
interval waits $(\rho_k-1)H/2$ on average.
Weighted by the call rate,
\begin{equation}
    Q_{ak}
    =
    r_{ak}
    \underbrace{\max(\rho_k-1,0)\,\frac{H}{2}}_{\text{Mean waiting time}},
    \label{eq:app-overload-penalty}
\end{equation}
and the cost compared at runtime is
\begin{equation}
    \operatorname{Cost}_{\mathrm{rt}}(P\mid\Phi)
    =
    \sum_{k\in\mathcal K}\sum_{a\in\mathcal A_k}
    \big(
    \underbrace{D_{ak}T_k}_{\text{Execution}}
    +
    \underbrace{Q_{ak}}_{\text{Waiting}}
    \big).
    \label{eq:app-runtime-cost}
\end{equation}
The penalty charges an overloaded \grp{} the mean waiting time of
its calls over the reevaluation interval and vanishes when there is
no overload. As load rises, it favors placements that spread
prefill-heavy agents over more ranks (\Cref{subsec:eval-dynamic}).
\section{Cost-Model Validation on All Datasets}
\label{sec:appendix-score}
\setcounter{figure}{0}
\renewcommand{\thefigure}{B.\arabic{figure}}

\begin{figure}[!tp]
  \centering
  \includegraphics{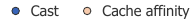}\\
  \vspace{-2.8pt}
  \hspace*{13.0bp}\subfigure[SWE-bench]{\hspace*{-13.0bp}\includegraphics{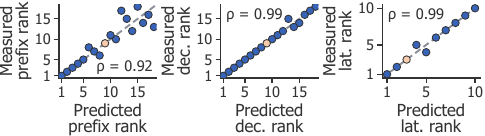}\hspace*{13.0bp}\label{fig:app-score-ranks-a}}\hspace*{-13.0bp}\null\\
  \hspace*{13.0bp}\subfigure[AppWorld]{\hspace*{-13.0bp}\includegraphics{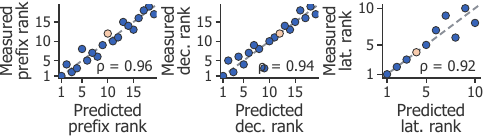}\hspace*{13.0bp}\label{fig:app-score-ranks-b}}\hspace*{-13.0bp}\null\\
  \hspace*{13.0bp}\subfigure[GDPval+GAIA]{\hspace*{-13.0bp}\includegraphics{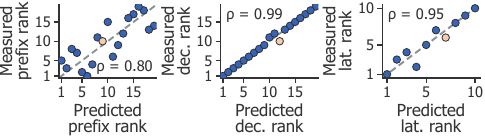}\hspace*{13.0bp}\label{fig:app-score-ranks-c}}\hspace*{-13.0bp}\null\\
  \hspace*{13.0bp}\subfigure[ALL]{\hspace*{-13.0bp}\includegraphics{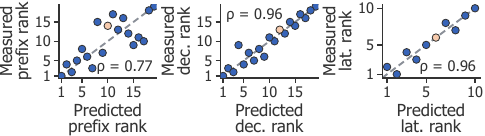}\hspace*{13.0bp}\label{fig:app-score-ranks-d}}\hspace*{-13.0bp}\null
\caption{Predicted versus measured ranks on each dataset, as in \Cref{fig:eval-score-terms}, with DP2~(4$\times$A6000) at 1.2 tasks/min on SWE-bench and
    AppWorld and 1.5 on GDPval+GAIA and ALL. Cache affinity places every agent on both DP ranks.}
  \Description{Four sub-figures, one above the other, one per dataset, each with three rank scatter plots and a dashed diagonal of
    equal ranks. Prefix-hit rank correlation is 0.92, 0.96, 0.80, and 0.77 on SWE-bench, AppWorld, GDPval+GAIA, and ALL, and
    decode-time rank correlation 0.99, 0.94, 0.99, and 0.96. By measured mean call latency, on SWE-bench (0.99) the placements the
    cost ranks 4 and 5 swap, on AppWorld (0.92) its first five are in measured order and four pairs among the five it ranks last are
    reversed, on GDPval+GAIA (0.95) the placement it ranks fourth is measured second and the placements it ranks 6 and 7 swap, and on
    ALL (0.96) the placements it ranks 1 and 2 swap, as do those it ranks 3 and 4 and those it ranks 7 and 8.}
  \label{fig:app-score-ranks}
\end{figure}

To evaluate whether the cost model captures relative placement
performance across workloads, we run ten placements per workload
with Qwen3-30B-A3B on DP2~(4$\times$A6000)
(\Cref{fig:app-score-ranks}).
Candidates include the lowest- and highest-cost placements,
the pool placement assigning every agent to both ranks,
and intermediate placements.
We replay the same trace to compare predicted and measured
rankings of prefix-cache hit rate, per-\grp{} decode time,
and mean call latency.

Predicted costs and measured mean call latency have Spearman
correlations of 0.92--0.99, while decode-time correlations
range from 0.94 to 0.99.
Prefix-cache hit-rate rankings agree closely on SWE-bench
and AppWorld ($\rho\geq0.92$), though less closely on the two
mixed workloads ($\rho=0.80$ and $0.77$).
Except for one candidate with a predicted cost close to the pool's,
every placement with a lower predicted cost than the pool
also has lower measured mean call latency, and every placement
with a higher predicted cost has higher latency.
These results support using the aggregate cost to rank placements
despite approximation errors in individual terms.

\begin{figure}[!tp]
  \centering
  \includegraphics{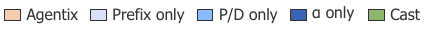}\\
  \vspace{-3.6pt}
  \hspace*{13.9bp}\subfigure[Mean call latency]{\hspace*{-13.9bp}\includegraphics{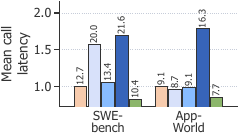}\hspace*{13.9bp}\label{fig:app-cost-terms-a}}\hspace*{-13.9bp}\null\hfill
  \hspace*{13.9bp}\subfigure[P99 call latency]{\hspace*{-13.9bp}\includegraphics{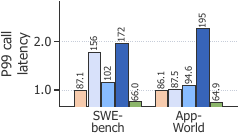}\hspace*{13.9bp}\label{fig:app-cost-terms-b}}\hspace*{-13.9bp}\null\\
  \hspace*{13.9bp}\subfigure[Mean E2E JCT]{\hspace*{-13.9bp}\includegraphics{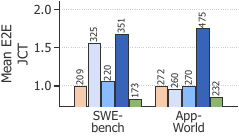}\hspace*{13.9bp}\label{fig:app-cost-terms-c}}\hspace*{-13.9bp}\null\hfill
  \hspace*{13.9bp}\subfigure[P99 E2E JCT]{\hspace*{-13.9bp}\includegraphics{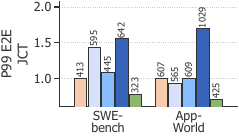}\hspace*{13.9bp}\label{fig:app-cost-terms-d}}\hspace*{-13.9bp}\null\\
  \hspace*{13.9bp}\subfigure[Prefix-cache hit rate]{\hspace*{-13.9bp}\includegraphics{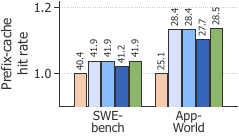}\hspace*{13.9bp}\label{fig:app-cost-terms-e}}\hspace*{-13.9bp}\null\hfill
  \hspace*{13.9bp}\subfigure[TPOT]{\hspace*{-13.9bp}\includegraphics{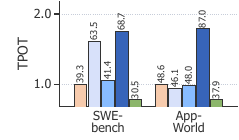}\hspace*{13.9bp}\label{fig:app-cost-terms-f}}\hspace*{-13.9bp}\null
\caption{Placements chosen by single terms of the cost model on SWE-bench and AppWorld with DP2~(2$\times$PRO~6000) at 2.1
    tasks/min. Each serves the placement its objective ranks first, unchanged during the run. Bars show ratios to Agentix, with
    values above them.
    Prefix only minimizes $\sum_k\sum_{a\in\mathcal A_k}D_{ak}$ (\Cref{eq:design-token-demand}, with $T_k$ fixed to 1). P/D only minimizes
    $\sum_k 1/(1-c_{\mathrm{pre}}\sum_{a\in\mathcal A_k}r_{ak}P_a)$, the prefill slowdown of \Cref{eq:design-step-time} with every
    prompt token counted. $\alpha$ only minimizes $\sum_k\alpha_k t_{\mathrm{wt}}$. All three take $\tau_k$, $H_a(\tau_k)$, $\alpha_k$, and
    $r_{ak}$ from the full model.
}
  \Description{Six bar charts in three rows of two, (a) mean and (b) P99 call latency, (c) mean and (d) P99 E2E JCT, (e)
    prefix-cache hit rate and (f) TPOT, each with SWE-bench and AppWorld and five bars per dataset, Agentix, prefix only, P/D
    only, alpha only, and Cast, relative to Agentix with each value above its bar. (a) Mean call latency: SWE-bench 12.7, 20.0,
    13.4, 21.6, and 10.4 seconds; AppWorld 9.1, 8.7, 9.1, 16.3, and 7.7. (b) P99 call latency: SWE-bench 87.1, 156, 102, 172, and
    66.0 seconds; AppWorld 86.1, 87.5, 94.6, 195, and 64.9. (c) Mean E2E JCT: SWE-bench 209, 325, 220, 351, and 173 seconds;
    AppWorld 272, 260, 270, 475, and 232. (d) P99 E2E JCT: SWE-bench 413, 595, 445, 642, and 323 seconds; AppWorld 607, 565, 609,
    1,029, and 425. (e) Prefix-cache hit rate: SWE-bench 40.4, 41.9, 41.9, 41.2, and 41.9 percent; AppWorld 25.1, 28.4, 28.4, 27.7,
    and 28.5. (f) TPOT: SWE-bench 39.3, 63.5, 41.4, 68.7, and 30.5 milliseconds; AppWorld 48.6, 46.1, 48.0, 87.0, and 37.9.}
  \label{fig:app-cost-terms}
\end{figure}

To test whether a single cost term suffices, we compare placements
selected by individual terms with those selected by the full model
on SWE-bench and AppWorld with DP2~(2$\times$PRO~6000)
(\Cref{fig:app-cost-terms}).
Only the full model improves on Agentix in every metric on both
workloads, reducing mean E2E JCT by 17\% and 15\% and
P99 E2E JCT by 22\% and 30\%, respectively.
Therefore, optimizing one effect alone can overlook other
execution costs.

\section{Workflows and Baselines}
\label{sec:appendix-workflows}
\setcounter{figure}{0}
\renewcommand{\thefigure}{C.\arabic{figure}}
\setcounter{table}{0}
\renewcommand{\thetable}{C.\arabic{table}}

\subsection{Workflows}
\label{sec:appendix-workflow-agents}

\begin{figure}[t]
  \setlength{\subfigcapskip}{-5.5pt}
  \centering
  \hspace*{9.2bp}\subfigure[Input tokens per call]{\hspace*{-9.2bp}\includegraphics{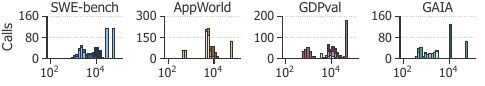}\hspace*{9.2bp}\label{fig:eval-workload-analysis-a}}\hspace*{-9.2bp}\null\\
  \hspace*{9.2bp}\subfigure[Output tokens per call]{\hspace*{-9.2bp}\includegraphics{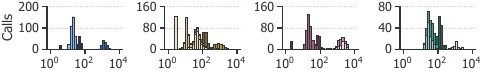}\hspace*{9.2bp}\label{fig:eval-workload-analysis-b}}\hspace*{-9.2bp}\null\\
  \hspace*{9.2bp}\subfigure[Reuse distance (s)]{\hspace*{-9.2bp}\includegraphics{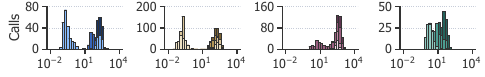}\hspace*{9.2bp}\label{fig:eval-workload-analysis-c}}\hspace*{-9.2bp}\null
\caption{Input, output, and reuse distance per call in the four workflow traces (colors = agents).}
  \Description{Workload analysis. Input and output lengths per call, and reuse distance (\Cref{subsec:serving-architecture}), in traces of AutoGen workflows solving tasks from AppWorld, SWE-bench, GDPval, and GAIA. Different colors represent individual agents within each workflow. Four rows of stacked histograms, one per dataset, with input tokens per call in (a), output tokens per call in
    (b), and in (c) the reuse time of each call that reuses its task's prefix, all on log axes. Mean input and output are 12.3K
    and 164 tokens for AppWorld, 18.8K and 291 for SWE-bench, 16.4K and 551 for GDPval, and 11.8K and 161 for GAIA; the mean
    input is 30 to 75 times the mean output. The document readers' 21K to 28K-token inputs and the coders' and writers' 0.8K to
    2.1K-token outputs form the upper modes of the distributions. 70 to 86 percent of the calls reuse their task's prefix, with
    mean reuse times of 90, 82, 288, and 20 seconds; calls inside one AppWorld or SWE-bench FileSurfer or AppWorld Executor
    episode reuse within 0.2 to 0.3 seconds at the median, while the Planners, the Orchestrator, and the Lead wait 35 to 486
    seconds. The y axes count calls: in (a) and (b) the bars of SWE-bench, AppWorld, GDPval, and GAIA add up to 592, 907, 688,
    and 431 calls of 37, 32, 31, and 32 tasks, in (c) to the 481, 779, 564, and 303 calls that reuse their task's prefix.}
  \label{fig:eval-workload-analysis}
\end{figure}

\Cref{tab:app-workflows} lists the agents and their roles in
each AutoGen workflow used in \Cref{subsec:eval-setup}.
\Cref{fig:eval-workload-analysis} shows the input length, output length,
and reuse distance of the calls in each workflow's recorded trace.

\begin{table}[!h]
  \caption{Agents of each workflow.}
  \label{tab:app-workflows}
  \centering
  \small
  \begin{tabular}{@{}l@{\hspace{6pt}}l@{\hspace{6pt}}p{1.7in}@{}}
    \hline
    Workflow & Agent & Role\\
    \hline
    SWE-bench & Planner & \raggedright Names the function to edit and the change, each round\tabularnewline
     & Coder & \raggedright Rewrites that function\tabularnewline
     & FileSurfer & \raggedright Finds the code the edit affects and where the next change is needed\tabularnewline
    \hline
    AppWorld & Orchestrator & \raggedright Says each round which APIs to look up and what to compute, then answers\tabularnewline
     & FileSurfer & \raggedright Reads the API documentation and names the APIs to use\tabularnewline
     & Coder & \raggedright Writes a Python program that calls the app APIs\tabularnewline
     & Executor & \raggedright Runs the program, fixes small errors, and reports the output\tabularnewline
    \hline
    GDPval & Planner & \raggedright Says each round what to look up, build, and write\tabularnewline
     & FileSurfer & \raggedright Reads the reference files and web pages and reports a fact\tabularnewline
     & Coder & \raggedright Writes a Python program that builds the deliverable files\tabularnewline
     & Writer & \raggedright Writes the full text of the deliverable\tabularnewline
    \hline
    GAIA & Lead & \raggedright Picks the next worker and its instruction at each step\tabularnewline
     & Searcher & \raggedright Runs Wikipedia searches and reports promising pages\tabularnewline
     & WebReader & \raggedright Reads the most relevant pages and reports a fact\tabularnewline
     & Writer & \raggedright Writes the final report and answer\tabularnewline
    \hline
  \end{tabular}
\end{table}

\subsection{Baseline Implementations}
\label{sec:appendix-baseline-impl}

We use the public implementations of DualMap, ThunderAgent,
and KVFlow.
Agentix has no public implementation. We reimplement it
in vLLM from its paper.

\subsubsection{vLLM}

The vLLM baseline uses default DP load balancing,
sending each call to the least-loaded rank.

\subsubsection{DualMap}

We run DualMap's public router in front of vLLM, exposing each
DP rank as a replica~\cite{yuan2026dualmap}.
An adapter supplies replayed calls with 512-token block hashes,
while the scheduler is unchanged.
We use each rank's GPU KV capacity and a 5\,s TTFT SLO.

\subsubsection{Agentix}

Our Agentix implementation combines a program-level MLFQ
scheduler with quantum preemption and starvation prevention
with its locality-aware load balancer~\cite{luo2026agentix}.
Calls with at most 2,048 prompt tokens go to the least-loaded
rank, whereas longer calls go to the rank selected for the program's
first long call.

\subsubsection{ThunderAgent}

We run ThunderAgent's public proxy in front of vLLM, exposing
each DP rank as a backend with its KV capacity and
metrics~\cite{kang2026thunderagent}.
An adapter connects replayed calls without changing program
pausing or backend assignment.

\subsubsection{KVFlow}

KVFlow uses workflow order to guide prefix eviction,
host-memory offloading, and prefetching before the next agent
call~\cite{pan2026kvflow}.
We disable overlapped KV prefetching because, in the official repository, it does not account for in-progress chunked prefill and causes out-of-memory errors.
We run one SGLang server per GPU on DP4~(4$\times$PRO~6000).
Each server has the same device KV capacity as the corresponding
vLLM engine and a host KV pool 1.4 times that size.

\section{Overhead}
\label{sec:appendix-overhead}
\setcounter{figure}{0}
\renewcommand{\thefigure}{D.\arabic{figure}}
\setcounter{table}{0}
\renewcommand{\thetable}{D.\arabic{table}}

To quantify the overhead added to serving, we measure placement
search, DP routing, the Runtime Monitor, and Prefix Cache GC
on the serving hosts' CPUs.
DP2~(4$\times$A6000) uses dual Xeon Gold 6326 processors,
and DP4~(4$\times$PRO~6000) uses dual Xeon Gold 6526Y processors.

\subsection{Placement Search}
\label{sec:appendix-overhead-search}

We measure search overhead across agent and rank counts
(\Cref{tab:app-overhead-search}).
The Router uses exhaustive search when the full candidate space
contains at most $40{,}000\,|\mathcal K|!$ placements,
merging placements equivalent under rank renumbering.
Otherwise, it uses coordinate descent from nine initial placements.
With the compiled cost model on eight threads, search takes
0.3--6.6\,s.
Runtime reevaluation starts from the current placement and runs
asynchronously to the engines, taking 0.04--3.4\,s per decision
on DP4.

\begin{table}[!h]
  \caption{Placement search using the compiled cost model on
    eight threads. Space counts placements after merging rank
    renumberings for exhaustive search and the full space for
    local search. Parentheses give the number of scored candidates.}
  \label{tab:app-overhead-search}
  \centering
  \small
  \begin{tabular}{@{}l@{\hspace{6pt}}l@{\hspace{6pt}}l@{\hspace{6pt}}r@{}}
    \hline
    Workflow (agents) & Space & Search & Time\\
    \hline
    \multicolumn{4}{@{}l}{\textit{DP2 (4$\times$A6000)}}\\
    SWE-bench (3) & 14 & Exhaustive & 0.3\,s\\
    AppWorld (4) & 41 & Exhaustive & 0.6\,s\\
    GDPval+GAIA (8) & 3{,}281 & Exhaustive & 1.3\,s\\
    ALL (15) & $1.4{\times}10^{7}$ & Local (561) & 0.5\,s\\
    \hline
    \multicolumn{4}{@{}l}{\textit{DP4 (4$\times$PRO 6000)}}\\
    SWE-bench (3) & 239 & Exhaustive & 2.3\,s\\
    AppWorld (4) & 2{,}747 & Exhaustive & 2.8\,s\\
    GDPval+GAIA (8) & $2.6{\times}10^{9}$ & Local (2{,}606) & 2.3\,s\\
    ALL (15) & $4.4{\times}10^{17}$ & Local (7{,}452) & 6.6\,s\\
    \hline
  \end{tabular}
\end{table}

\subsection{DP Routing}
\label{sec:appendix-overhead-routing}

We measure per-call routing overhead on 15K-token prompts
with four DP ranks (\Cref{tab:app-overhead-routing}).
Median routing time is 19\,$\mu$s for an agent--task pair's
first call and 4.2\,$\mu$s for subsequent calls.
Prompt-based agent and task identification adds 1.5\,$\mu$s.

\begin{table}[!h]
  \caption{Per-call routing cost.}
  \label{tab:app-overhead-routing}
  \centering
  \small
  \begin{tabular}{@{}l@{\hspace{8pt}}r@{\hspace{8pt}}r@{}}
    \hline
    Router & Median & P99\\
    \hline
    vLLM least-loaded & 2.1\,$\mu$s & 3.8\,$\mu$s\\
    \sys{}, first call of a pair & 19\,$\mu$s & 33\,$\mu$s\\
    \sys{}, later calls of a pair & 4.2\,$\mu$s & 7.8\,$\mu$s\\
    \hline
  \end{tabular}
\end{table}

\subsection{Runtime Monitor}
\label{sec:appendix-overhead-monitor}

We measure statistics updates at call completion and periodic
profile snapshots (\Cref{tab:app-overhead-monitor}).
The Monitor reads statistics from the preceding 300\,s every
60\,s.
Updates take 8\,$\mu$s at the median, and snapshots take 5\,ms.
Storage is bounded to 16{,}384 chains and 8{,}192 samples per agent.

\begin{table}[!h]
  \caption{Runtime Monitor cost.}
  \label{tab:app-overhead-monitor}
  \centering
  \small
  \begin{tabular}{@{}l@{\hspace{8pt}}l@{}}
    \hline
    Operation & Cost\\
    \hline
    Statistics update at call completion
      & 8\,$\mu$s median, 26\,$\mu$s P99\\
    Profile snapshot (every 60\,s)
      & 5\,ms, 6\,KB JSON\\
    \hline
  \end{tabular}
\end{table}

\subsection{Prefix Cache GC}
\label{sec:appendix-overhead-gc}

We measure GC's memory and processing overhead on
DP4~(4$\times$PRO~6000) (\Cref{tab:app-overhead-gc}).
The reference map for 18{,}562 KV blocks uses 3.6\,MB of host
memory per rank and no additional GPU memory.
Blocks are tagged at call admission, and release signals are
processed between engine steps.
Over a 54-minute ALL run at 4.2 tasks/min, 1{,}360 block-freeing
releases take 0.80--4.40\,s per rank in total, at most 0.14\% of
elapsed run time.

\begin{table}[!h]
  \caption{Prefix Cache GC cost.}
  \label{tab:app-overhead-gc}
  \centering
  \small
  \begin{tabular}{@{}l@{\hspace{8pt}}m{1.6in}@{}}
    \hline
    Operation or resource & Cost\\
    \hline
    Host memory (reference map) & 3.6\,MB per rank\\
    Additional GPU memory & 0\\
    Tagging at admission
      & 0.13\,ms (8K-token prompt), 1.7\,ms (100K-token prompt)\\
    Release handling & 6.9\,ms median, 38.0\,ms P99\\
    \hline
  \end{tabular}
\end{table}

\subsection{Proactive Inter-Call KV Migration}
\label{sec:appendix-overhead-migration}

We measure the memory and transfer cost of proactive KV migration on
DP2~(2$\times$PRO~6000) (\Cref{tab:app-overhead-mig}).
Prefix blocks are copied through a 6\,GiB page-locked shared-memory
arena via dedicated per-GPU CUDA copy streams using no additional
GPU memory.
Over the 40-minute shift run (\Cref{fig:eval-dynamic}), 7 migrated
chains (77.5K tokens) complete asynchronously in 2.0\,s total
(0.08\% of run time).

\begin{table}[!h]
  \caption{Proactive KV migration cost (PRO~6000, PCIe~Gen5).}
  \label{tab:app-overhead-mig}
  \centering
  \small
  \begin{tabular}{@{}l@{\hspace{8pt}}m{1.6in}@{}}
    \hline
    Operation or resource & Cost\\
    \hline
    Host memory (pinned arena) & 6\,GiB shared across ranks\\
    Additional GPU memory & 0\\
    Copy bandwidth (64K tok) & 27.8\,GB/s D2H, 46.4\,GB/s H2D\\
    64K-token background transfer & 380\,ms (240\,ms D2H + 140\,ms H2D)\\
    40-min dynamic shift total & 2.0\,s (7 chains, 0.08\% of run time)\\
    \hline
  \end{tabular}
\end{table}

\section{Results on All Workloads, Models, and Eight DP Ranks}
\label{sec:appendix-additional}
\label{sec:appendix-all-workloads}
\setcounter{figure}{0}
\renewcommand{\thefigure}{E.\arabic{figure}}

We evaluate whether the main performance gains persist across
workloads, model families, deployment sizes, and input:output ratios.

\subsection{Tail Latency, Prefix Reuse, and TPOT on All Workloads}
\label{sec:appendix-main}

\begin{figure}[!tp]
  \centering
  \includegraphics{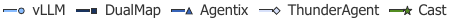}\\
  \vspace{-2.8pt}
  \hspace*{15.7bp}\subfigure[P99 call latency]{\hspace*{-15.7bp}\includegraphics{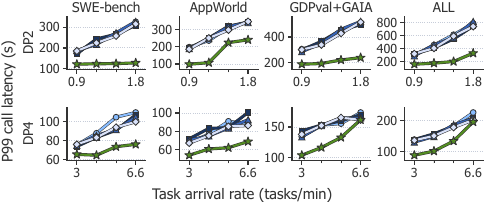}\hspace*{15.7bp}\label{fig:app-main-grids-a}}\hspace*{-15.7bp}\null\\
  \hspace*{16.5bp}\subfigure[P99 E2E JCT]{\hspace*{-16.5bp}\includegraphics{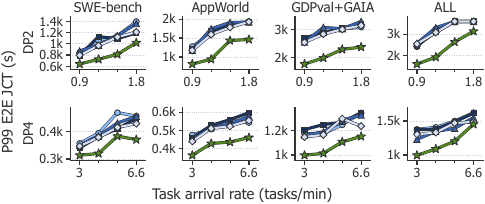}\hspace*{16.5bp}\label{fig:app-main-grids-b}}\hspace*{-16.5bp}\null\\
  \hspace*{14.1bp}\subfigure[Prefix-cache hit rate]{\hspace*{-14.1bp}\includegraphics{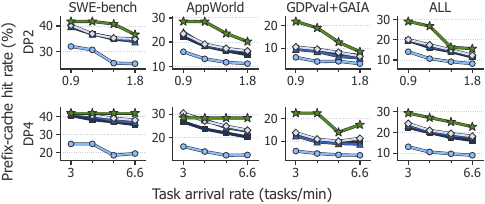}\hspace*{14.1bp}\label{fig:app-main-grids-c}}\hspace*{-14.1bp}\null\\
  \hspace*{15.7bp}\subfigure[TPOT]{\hspace*{-15.7bp}\includegraphics{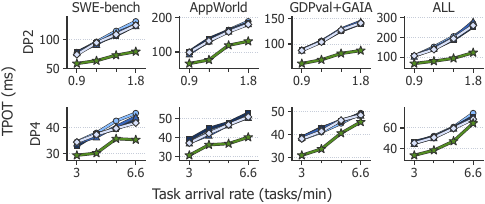}\hspace*{15.7bp}\label{fig:app-main-grids-d}}\hspace*{-15.7bp}\null
\caption{P99 call latency, P99 E2E JCT, prefix-cache hit rate, and TPOT for the runs of \Cref{fig:eval-main} on DP2~(4$\times$A6000) and DP4~(4$\times$PRO~6000).}
  \Description{Four blocks of line charts, one above the other, (a) P99 call latency, (b) P99 E2E JCT, (c) prefix-cache hit rate,
    and (d) TPOT,
    each with two rows (A6000, PRO 6000) and four dataset columns against the request rate in tasks per minute, for vLLM, DualMap,
    Agentix, ThunderAgent, and Cast. On A6000 Cast's P99 is 29 to 64 percent below Agentix's at every point (121 to 128 seconds
    on SWE-bench while Agentix's rises from 187 to 328) and 28 to 67 percent below vLLM's and DualMap's; on PRO 6000 it is 2 to 33
    percent below Agentix's and 5 to 37 percent below vLLM's and DualMap's. Cast's P99 E2E JCT is 13 to 46 percent below Agentix's
    at every point on A6000 and 6 to 20 percent on PRO 6000. On A6000 Cast's prefix hit is 1.8 to 12.4 points
    higher than Agentix's, 1.7 to 12.0 points higher than DualMap's, and 5.3 to 16.0 points higher than vLLM's at every point;
    on PRO 6000 it is 0.5 to 12.6 points higher than Agentix's except on
    AppWorld at 3.0 tasks per minute, where it is 1.7 points lower, 9.9 to 23.4 points higher than vLLM's, and 1.4 to 12.1 points higher
    than DualMap's. Cast's TPOT is 24 to 56 percent lower than vLLM's, DualMap's, and Agentix's at every point on A6000 and 6 to 29
    percent lower on PRO 6000.}
  \label{fig:app-main-grids}
\end{figure}

To check whether the trends on ALL hold across workloads,
we compare P99 call latency, P99 E2E JCT, prefix-cache hit rate,
and TPOT at every workload and task arrival rate on
DP2~(4$\times$A6000) and DP4~(4$\times$PRO~6000)
(\Cref{fig:app-main-grids}).
The overall trends in \Cref{fig:eval-main-all} hold across workloads.

\subsection{Other Model Families}
\label{sec:appendix-models}

\begin{figure}[!tp]
  \centering
  \includegraphics{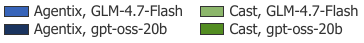}\\
  \vspace{-3.0pt}
  \hspace*{13.9bp}\subfigure[Mean call latency]{\hspace*{-13.9bp}\includegraphics{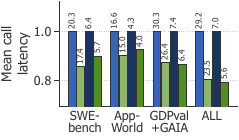}\hspace*{13.9bp}\label{fig:app-models-a}}\hspace*{-13.9bp}\null\hfill
  \hspace*{14.0bp}\subfigure[P99 call latency]{\hspace*{-14.0bp}\includegraphics{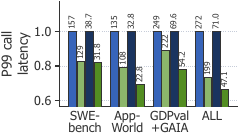}\hspace*{14.0bp}\label{fig:app-models-b}}\hspace*{-14.0bp}\null\\
  \hspace*{13.9bp}\subfigure[Mean E2E JCT]{\hspace*{-13.9bp}\includegraphics{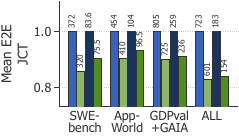}\hspace*{13.9bp}\label{fig:app-models-c}}\hspace*{-13.9bp}\null\hfill
  \hspace*{14.0bp}\subfigure[P99 E2E JCT]{\hspace*{-14.0bp}\includegraphics{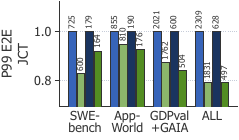}\hspace*{14.0bp}\label{fig:app-models-d}}\hspace*{-14.0bp}\null\\
  \hspace*{13.9bp}\subfigure[Prefix-cache hit rate]{\hspace*{-13.9bp}\includegraphics{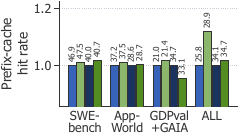}\hspace*{13.9bp}\label{fig:app-models-e}}\hspace*{-13.9bp}\null\hfill
  \hspace*{14.0bp}\subfigure[TPOT]{\hspace*{-14.0bp}\includegraphics{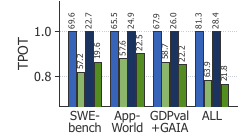}\hspace*{14.0bp}\label{fig:app-models-f}}\hspace*{-14.0bp}\null
  \caption{Agentix and \sys{} with GLM-4.7-Flash and gpt-oss-20b on DP4~(4$\times$PRO~6000) at 4.2 tasks/min, relative to Agentix on the same model, with values above the bars.}
  \Description{Six bar charts in three rows of two, (a) mean and (b) P99 call latency, (c) mean and (d) P99 E2E JCT, (e)
    prefix-cache hit rate and (f) TPOT, each normalized to Agentix on the same model, with the four datasets SWE-bench, AppWorld,
    GDPval+GAIA, and ALL and four bars per dataset, model by model: a blue Agentix bar at 1 and a green \sys{} bar for
    GLM-4.7-Flash, then a dark blue Agentix bar at 1 and a dark green \sys{} bar for gpt-oss-20b. On SWE-bench, AppWorld, GDPval+GAIA, and ALL, \sys{}'s mean call latency is
    0.86, 0.90, 0.87, and 0.80 of Agentix's on GLM-4.7-Flash and 0.90, 0.93, 0.87, and 0.79 on gpt-oss-20b; its P99 call latency
    0.83, 0.80, 0.89, and 0.73, and 0.82, 0.69, 0.78, and 0.66; its mean E2E JCT 0.86, 0.90, 0.90, and 0.83, and 0.90, 0.93, 0.91,
    and 0.84; its P99 E2E JCT 0.83, 0.95, 0.87, and 0.79, and 0.92, 0.93, 0.84, and 0.79; its prefix-cache hit rate 1.01, 1.01,
    1.02, and 1.12, and 1.02, 1.00, 0.96, and 1.02; and its TPOT 0.82, 0.88, 0.86, and 0.79, and 0.87, 0.90, 0.85, and 0.77.}
  \label{fig:app-models}
\end{figure}

To test whether the gains extend beyond Qwen, we evaluate
GLM-4.7-Flash and gpt-oss-20b on DP4~(4$\times$PRO~6000)
at 4.2 tasks/min (\Cref{fig:app-models}).
\sys{} improves performance over Agentix on both models.

\subsection{Eight DP Ranks}
\label{sec:appendix-dp8}

\begin{figure}[!tp]
  \centering
  \includegraphics{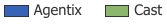}\\
  \vspace{-2.8pt}
  \hspace*{13.9bp}\subfigure[Mean call latency]{\hspace*{-13.9bp}\includegraphics{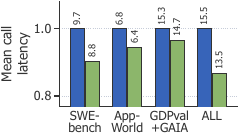}\hspace*{13.9bp}\label{fig:app-dp8-a}}\hspace*{-13.9bp}\null\hfill
  \hspace*{14.0bp}\subfigure[P99 call latency]{\hspace*{-14.0bp}\includegraphics{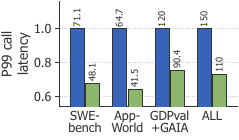}\hspace*{14.0bp}\label{fig:app-dp8-b}}\hspace*{-14.0bp}\null\\
  \hspace*{13.9bp}\subfigure[Mean E2E JCT]{\hspace*{-13.9bp}\includegraphics{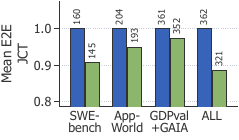}\hspace*{13.9bp}\label{fig:app-dp8-c}}\hspace*{-13.9bp}\null\hfill
  \hspace*{14.0bp}\subfigure[P99 E2E JCT]{\hspace*{-14.0bp}\includegraphics{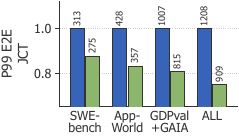}\hspace*{14.0bp}\label{fig:app-dp8-d}}\hspace*{-14.0bp}\null\\
  \hspace*{13.9bp}\subfigure[Prefix-cache hit rate]{\hspace*{-13.9bp}\includegraphics{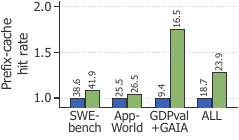}\hspace*{13.9bp}\label{fig:app-dp8-e}}\hspace*{-13.9bp}\null\hfill
  \hspace*{14.0bp}\subfigure[TPOT]{\hspace*{-14.0bp}\includegraphics{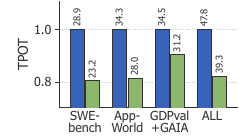}\hspace*{14.0bp}\label{fig:app-dp8-f}}\hspace*{-14.0bp}\null
\caption{Agentix and \sys{} with DP8~(8$\times$PRO~6000) at 13.2 tasks/min, normalized to Agentix, with values above the bars.}
  \Description{Six bar charts in three rows of two, (a) mean and (b) P99 call latency, (c) mean and (d) P99 E2E JCT, (e)
    prefix-cache hit rate and (f) TPOT, each with the four datasets SWE-bench, AppWorld, GDPval+GAIA, and ALL and two bars per
    dataset, a blue Agentix bar at 1 and a green \sys{} bar: \sys{}'s mean call latency is 0.90, 0.94, 0.97, and 0.87 of
    Agentix's, its P99 call latency 0.68, 0.64, 0.76, and 0.73, its mean E2E JCT 0.91, 0.95, 0.98, and 0.89, its P99 E2E JCT 0.88,
    0.83, 0.81, and 0.75, its prefix-cache hit rate 1.09, 1.04, 1.75, and 1.28, and its TPOT 0.81, 0.81, 0.90, and 0.82.}
  \label{fig:app-dp8-sweep}
\end{figure}

To evaluate agent placement at a larger scale, we run
DP8~(8$\times$PRO~6000) with one rank per GPU
(\Cref{fig:app-dp8-sweep}).
We replay each dataset's trace twice to match the per-rank load
of DP4 at 6.6 tasks/min and compare \sys{}'s static placement
with Agentix.
The gains persist on every dataset.
\Cref{sec:appendix-dp8-mechanisms} analyzes the mechanisms
in this run.

\subsection{Sensitivity to the Input:Output Ratio}
\label{sec:appendix-io-ratio}

\begin{figure}[!tp]
  \centering
  \includegraphics{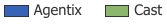}\\
  \vspace{-2.8pt}
  \hspace*{13.9bp}\subfigure[Mean call latency]{\hspace*{-13.9bp}\includegraphics{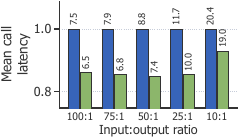}\hspace*{13.9bp}\label{fig:app-io-ratio-a}}\hspace*{-13.9bp}\null\hfill
  \hspace*{13.9bp}\subfigure[P99 call latency]{\hspace*{-13.9bp}\includegraphics{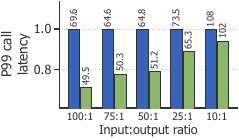}\hspace*{13.9bp}\label{fig:app-io-ratio-b}}\hspace*{-13.9bp}\null\\
  \hspace*{13.9bp}\subfigure[Mean E2E JCT]{\hspace*{-13.9bp}\includegraphics{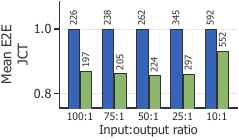}\hspace*{13.9bp}\label{fig:app-io-ratio-c}}\hspace*{-13.9bp}\null\hfill
  \hspace*{13.9bp}\subfigure[P99 E2E JCT]{\hspace*{-13.9bp}\includegraphics{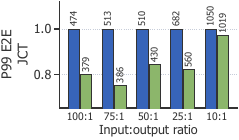}\hspace*{13.9bp}\label{fig:app-io-ratio-d}}\hspace*{-13.9bp}\null\\
  \hspace*{13.9bp}\subfigure[Prefix-cache hit rate]{\hspace*{-13.9bp}\includegraphics{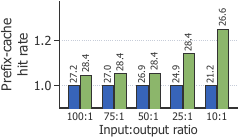}\hspace*{13.9bp}\label{fig:app-io-ratio-e}}\hspace*{-13.9bp}\null\hfill
  \hspace*{13.9bp}\subfigure[TPOT]{\hspace*{-13.9bp}\includegraphics{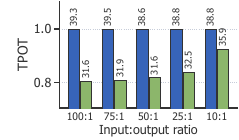}\hspace*{13.9bp}\label{fig:app-io-ratio-f}}\hspace*{-13.9bp}\null
\caption{Agentix and \sys{} with the Executor's and Orchestrator's outputs lengthened to an N:1 input:output ratio, on AppWorld with DP4~(4$\times$PRO~6000) at 4.2 tasks/min. Bars show ratios to Agentix, with values above them, and 100:1 is the recorded trace.}
  \Description{Six bar charts in three rows of two, (a) mean and (b) P99 call latency, (c) mean and (d) P99 E2E JCT, (e)
    prefix-cache hit rate and (f) TPOT, each with the input:output ratios 100:1, 75:1, 50:1, 25:1, and 10:1 of the Executor and the
    Orchestrator and two bars per ratio, a blue Agentix bar at 1 and a green Cast bar relative to it, the value above each bar.
    (a) Mean call latency: Agentix 7.5, 7.9, 8.8, 11.7, and 20.4 seconds, Cast 6.5, 6.8, 7.4, 10.0, and 19.0 (0.85 to 0.93).
    (b) P99 call latency: Agentix 69.6, 64.6, 64.8, 73.5, and 108 seconds, Cast 49.5, 50.3, 51.2, 65.3, and 102 (0.71 to 0.94).
    (c) Mean E2E JCT: Agentix 226, 238, 262, 345, and 592 seconds, Cast 197, 205, 224, 297, and 552 (0.86 to 0.93). (d) P99 E2E
    JCT: Agentix 474, 513, 510, 682, and 1,050 seconds, Cast 379, 386, 430, 560, and 1,019 (0.75 to 0.97). (e) Prefix-cache hit
    rate: Agentix 27.2, 27.0, 26.9, 24.9, and 21.2 percent, Cast 28.4, 28.4, 28.4, 28.4, and 26.6 (1.05 to 1.25). (f) TPOT:
    Agentix 39.3, 39.5, 38.6, 38.8, and 38.8 ms, Cast 31.6, 31.9, 31.6, 32.5, and 35.9 (0.80 to 0.92).}
  \label{fig:app-io-ratio}
\end{figure}

To evaluate sensitivity to agent input:output ratios,
we retain AppWorld's call structure and lengthen the outputs
of the Executor and Orchestrator (\Cref{fig:app-io-ratio}).
On DP4~(4$\times$PRO~6000) at 4.2 tasks/min, we repeat their
recorded output tokens to lower their ratios to 10:1,
keeping prompts, tool times, and the other agents unchanged.

Relative to Agentix, mean call latency and mean E2E JCT decrease
by 14--15\% and 13--14\%, respectively, from 100:1 to 25:1,
and both decrease by 7\% at 10:1.
TPOT is 16--20\% lower up to 25:1 and 8\% lower at 10:1.
As outputs grow longer, \sys{}'s hit-rate advantage over Agentix
increases while its latency and TPOT gains shrink.
This is consistent with decoding accounting for a larger share
of execution, reducing the relative impact of prefill savings.

\section{Mechanism Analysis on All Datasets}
\label{sec:appendix-mechanisms}
\setcounter{figure}{0}
\renewcommand{\thefigure}{F.\arabic{figure}}

We examine whether the prefix-retention, prefill--decode
interference, and expert-overlap effects observed in
\Cref{subsec:eval-mechanism} hold across datasets and deployments.
Experiments use 4.2 tasks/min on DP4 and 1.2 tasks/min on DP2,
except that the DP2 expert-union experiments use 1.5 tasks/min
for GDPval+GAIA and ALL.
Reuse-distance bins without bars contain less than 0.1\%
of reusable tokens or have no hits.
In the expert-union plots, \Grp{}~$k$ corresponds to DP rank $k$.

\subsection{Prefix Retention}
\label{sec:appendix-retention}

\begin{figure}[!tp]
  \centering
  \includegraphics{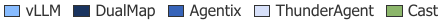}\\
  \vspace{-2.5pt}
  \hspace*{15.7bp}\subfigure[SWE-bench, DP2]{\hspace*{-15.7bp}\includegraphics{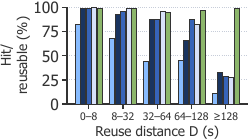}\hspace*{15.7bp}\label{fig:app-hit-by-distance-a}}\hspace*{-15.7bp}\null\hfill
  \hspace*{5.0bp}\subfigure[SWE-bench, DP4]{\hspace*{-5.0bp}\includegraphics{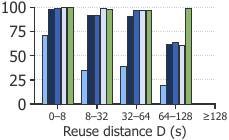}\hspace*{5.0bp}\label{fig:app-hit-by-distance-b}}\hspace*{-5.0bp}\null\\
  \hspace*{15.7bp}\subfigure[AppWorld, DP2]{\hspace*{-15.7bp}\includegraphics{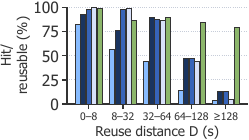}\hspace*{15.7bp}\label{fig:app-hit-by-distance-c}}\hspace*{-15.7bp}\null\hfill
  \hspace*{5.0bp}\subfigure[AppWorld, DP4]{\hspace*{-5.0bp}\includegraphics{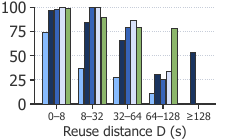}\hspace*{5.0bp}\label{fig:app-hit-by-distance-d}}\hspace*{-5.0bp}\null\\
  \hspace*{15.7bp}\subfigure[GDPval+GAIA, DP2]{\hspace*{-15.7bp}\includegraphics{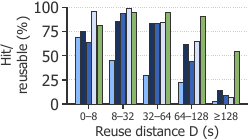}\hspace*{15.7bp}\label{fig:app-hit-by-distance-e}}\hspace*{-15.7bp}\null\hfill
  \hspace*{5.0bp}\subfigure[GDPval+GAIA, DP4]{\hspace*{-5.0bp}\includegraphics{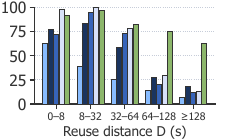}\hspace*{5.0bp}\label{fig:app-hit-by-distance-f}}\hspace*{-5.0bp}\null\\
  \hspace*{15.7bp}\subfigure[ALL, DP2]{\hspace*{-15.7bp}\includegraphics{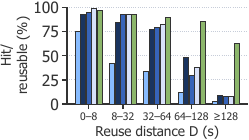}\hspace*{15.7bp}\label{fig:app-hit-by-distance-g}}\hspace*{-15.7bp}\null\hfill
  \hspace*{5.0bp}\subfigure[ALL, DP4]{\hspace*{-5.0bp}\includegraphics{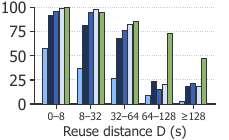}\hspace*{5.0bp}\label{fig:app-hit-by-distance-h}}\hspace*{-5.0bp}\null
\caption{Hit/reusable by reuse distance on each dataset: DP2~(4$\times$A6000) at 1.2 tasks/min (left) and DP4~(4$\times$PRO~6000) at 4.2 tasks/min (right).}
  \Description{Eight panels of grouped bars in four rows, one row per dataset, A6000 on the left and RTX PRO 6000 on the right,
    over five reuse-distance bins for vLLM, DualMap, Agentix, ThunderAgent, and Cast. On A6000, beyond 128 seconds Cast hits
    99, 79, 55, and 62 percent of the reusable tokens on SWE-bench, AppWorld, GDPval+GAIA, and ALL, and the baselines 11 to 33, 4 to
    13, 3 to 14, and 3 to 9 percent; between 64 and 128 seconds Cast hits 85 to 97 percent and the baselines 12 to 87. On RTX
    PRO 6000, between 64 and 128 seconds Cast hits 99, 79, 75, and 73 percent and the baselines 20 to 64, 11 to 34, 14 to 29, and
    9 to 23 percent; beyond 128 seconds, where SWE-bench has almost no reusable tokens and AppWorld under 1 percent of them, Cast hits 63 and
    47 percent on GDPval+GAIA and ALL and the baselines 7 to 19 and 3 to 21; on AppWorld only DualMap hits any, 54 percent. Within 8 seconds every system but vLLM hits 64 to 100
    percent on A6000 and 72 to 100 percent on RTX PRO 6000.}
  \label{fig:app-hit-by-distance}
\end{figure}

To evaluate long-distance prefix retention, we compare
hit/reusable by reuse distance across all datasets on DP2 and DP4
(\Cref{fig:app-hit-by-distance}).
\sys{} preserves more reuse beyond 64\,s than the baselines.

\subsection{Prefill--Decode Interference}
\label{sec:appendix-interference}

\begin{figure}[!tp]
  \centering
  \includegraphics{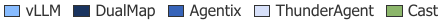}\\
  \vspace{-2.5pt}
  \hspace*{16.7bp}\subfigure[SWE-bench]{\hspace*{-16.7bp}\includegraphics{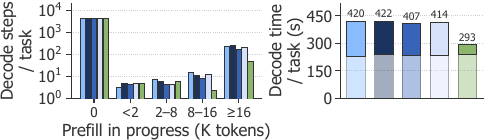}\hspace*{16.7bp}\label{fig:app-decode-exposure-a}}\hspace*{-16.7bp}\null\\
  \hspace*{16.7bp}\subfigure[AppWorld]{\hspace*{-16.7bp}\includegraphics{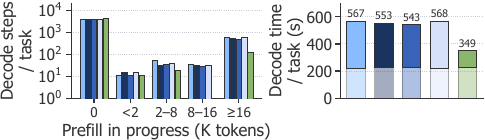}\hspace*{16.7bp}\label{fig:app-decode-exposure-b}}\hspace*{-16.7bp}\null\\
  \hspace*{16.7bp}\subfigure[GDPval+GAIA]{\hspace*{-16.7bp}\includegraphics{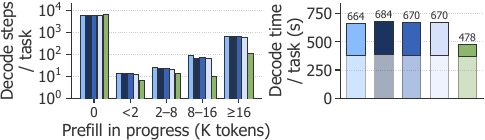}\hspace*{16.7bp}\label{fig:app-decode-exposure-c}}\hspace*{-16.7bp}\null\\
  \hspace*{16.7bp}\subfigure[ALL]{\hspace*{-16.7bp}\includegraphics{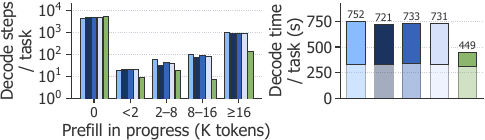}\hspace*{16.7bp}\label{fig:app-decode-exposure-d}}\hspace*{-16.7bp}\null
\caption{Prefill--decode interference on each dataset, as in \Cref{fig:eval-decode-exposure}, with DP2~(4$\times$A6000) at 1.2 tasks/min.}
  \Description{Four pairs of panels, one above the other, one per dataset: decode steps per task by the missed-prefill size in
    progress on the same DP rank on a log axis, and decode time per task. With a prefill of 16K or more missed tokens in progress
    Cast runs 51, 124, 115, and 145 decode steps per task on SWE-bench, AppWorld, GDPval+GAIA, and ALL, and the baselines 176 to
    263, 491 to 591, 602 to 703, and 921 to 1,063. Decode time per task is 293, 349, 478, and 449 seconds for Cast and 407 to 422,
    543 to 568, 664 to 684, and 721 to 752 for the baselines, of which steps with a prefill in progress take 54, 120, 107, and 143
    seconds for Cast and 173 to 190, 318 to 348, 285 to 295, and 394 to 425 for the baselines.}
  \label{fig:app-decode-exposure}
\end{figure}

\begin{figure}[!tp]
  \centering
  \includegraphics{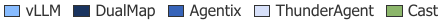}\\
  \vspace{-2.5pt}
  \hspace*{16.7bp}\subfigure[SWE-bench]{\hspace*{-16.7bp}\includegraphics{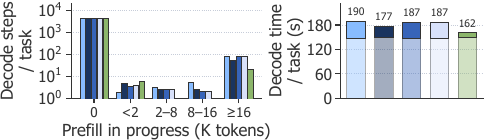}\hspace*{16.7bp}\label{fig:app-decode-exposure-pro-a}}\hspace*{-16.7bp}\null\\
  \hspace*{16.7bp}\subfigure[AppWorld]{\hspace*{-16.7bp}\includegraphics{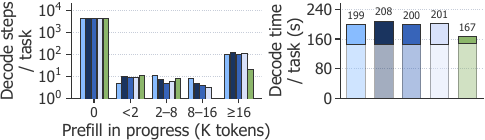}\hspace*{16.7bp}\label{fig:app-decode-exposure-pro-b}}\hspace*{-16.7bp}\null\\
  \hspace*{16.7bp}\subfigure[GDPval+GAIA]{\hspace*{-16.7bp}\includegraphics{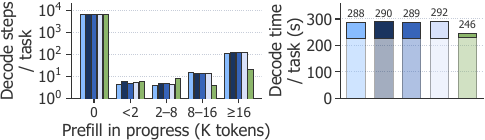}\hspace*{16.7bp}\label{fig:app-decode-exposure-pro-c}}\hspace*{-16.7bp}\null\\
  \hspace*{16.7bp}\subfigure[ALL]{\hspace*{-16.7bp}\includegraphics{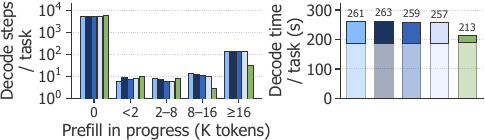}\hspace*{16.7bp}\label{fig:app-decode-exposure-pro-d}}\hspace*{-16.7bp}\null
\caption{Prefill--decode interference on each dataset, as in \Cref{fig:eval-decode-exposure}, with DP4~(4$\times$PRO~6000) at 4.2 tasks/min.}
  \Description{Four pairs of panels, one above the other, one per dataset: decode steps per task by the missed-prefill size in
    progress on the same DP rank on a log axis, and decode time per task. With a prefill of 16K or more missed tokens in progress
    Cast runs 20, 21, 20, and 32 decode steps per task on SWE-bench, AppWorld, GDPval+GAIA, and ALL, and the baselines 55 to 85,
    97 to 120, 117 to 127, and 136 to 145. Decode time per task is 162, 167, 246, and 213 seconds for Cast and 177 to 190, 199 to
    208, 288 to 292, and 257 to 263 for the baselines, of which steps with a prefill in progress take 12, 18, 17, and 23 seconds for
    Cast and 29 to 42, 53 to 63, 62 to 66, and 71 to 77 for the baselines.}
  \label{fig:app-decode-exposure-pro}
\end{figure}

To evaluate decoding's exposure to prefill, we compare decode
step counts and times with concurrent prefill across all datasets
on DP2 and DP4
(\Cref{fig:app-decode-exposure,fig:app-decode-exposure-pro}).
The systems execute the same number of decode steps per task,
whereas \sys{} reduces the steps overlapping long prefills
and the total decode time.

\subsection{Expert Overlap}
\label{sec:appendix-expert-union}

\begin{figure}[!tp]
  \centering
  \includegraphics{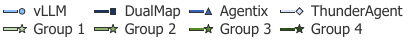}\\
  \vspace{-4.4pt}
  \hspace*{10.4bp}\subfigure[SWE-bench, DP2]{\hspace*{-10.4bp}\includegraphics{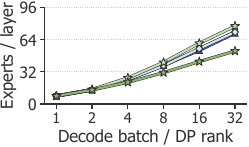}\hspace*{10.4bp}\label{fig:app-expert-union-a}}\hspace*{-10.4bp}\null\hfill
  \hspace*{6.0bp}\subfigure[SWE-bench, DP4]{\hspace*{-6.0bp}\includegraphics{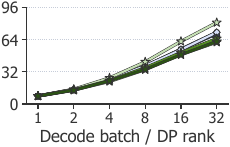}\hspace*{6.0bp}\label{fig:app-expert-union-b}}\hspace*{-6.0bp}\null\\
  \hspace*{10.4bp}\subfigure[AppWorld, DP2]{\hspace*{-10.4bp}\includegraphics{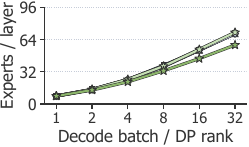}\hspace*{10.4bp}\label{fig:app-expert-union-c}}\hspace*{-10.4bp}\null\hfill
  \hspace*{6.0bp}\subfigure[AppWorld, DP4]{\hspace*{-6.0bp}\includegraphics{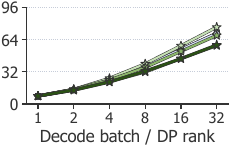}\hspace*{6.0bp}\label{fig:app-expert-union-d}}\hspace*{-6.0bp}\null\\
  \hspace*{10.4bp}\subfigure[GDPval+GAIA, DP2]{\hspace*{-10.4bp}\includegraphics{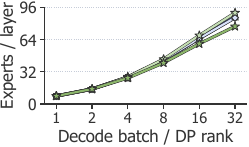}\hspace*{10.4bp}\label{fig:app-expert-union-e}}\hspace*{-10.4bp}\null\hfill
  \hspace*{6.0bp}\subfigure[GDPval+GAIA, DP4]{\hspace*{-6.0bp}\includegraphics{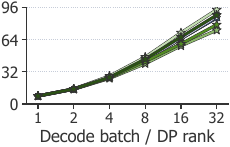}\hspace*{6.0bp}\label{fig:app-expert-union-f}}\hspace*{-6.0bp}\null\\
  \hspace*{10.4bp}\subfigure[ALL, DP2]{\hspace*{-10.4bp}\includegraphics{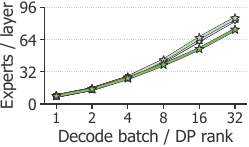}\hspace*{10.4bp}\label{fig:app-expert-union-g}}\hspace*{-10.4bp}\null\hfill
  \hspace*{6.0bp}\subfigure[ALL, DP4]{\hspace*{-6.0bp}\includegraphics{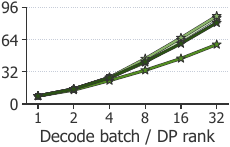}\hspace*{6.0bp}\label{fig:app-expert-union-h}}\hspace*{-6.0bp}\null
\caption{Active expert union per layer versus decode batch size per DP rank on each dataset. Left: DP2~(4$\times$A6000) at 1.2 tasks/min on SWE-bench and
    AppWorld and 1.5 on GDPval+GAIA and ALL. Right: DP4~(4$\times$PRO~6000) at 4.2 tasks/min.}
  \Description{Eight line charts in four rows, one row per dataset, A6000 on the left and RTX PRO 6000 on the right, of active
    experts per layer against the decode batch size per DP rank from 1 to 32, for vLLM, DualMap, Agentix, ThunderAgent, and Cast's
    DP ranks, Group 1 and 2 on A6000 and Group 1 to 4 on RTX PRO 6000; every line starts at 8 experts for one request. At 32
    requests per DP rank the four baselines activate 70 to 72, 70 to 71, 86 to 87, and 84 to 85 experts per layer on A6000 and 70 to 71,
    70, 86 to 87, and 84 on RTX PRO 6000 for SWE-bench, AppWorld, GDPval+GAIA, and ALL. On A6000, Group 1 activates 1 to 9
    percent more than the baselines' mean and Group 2 26, 17, 10, and 12 percent fewer. On RTX PRO 6000, Group 1 activates 14, 9,
    9, and 2 percent more; Group 2 13, 3, and 15 percent fewer on the first three datasets and 4 percent more on ALL; Group 3 8,
    17, 8, and 29 percent fewer; and Group 4 12 and 16 percent fewer on SWE-bench and AppWorld, 3 percent more on GDPval+GAIA,
    and 4 percent fewer on ALL.}
  \label{fig:app-expert-union}
\end{figure}

To evaluate expert locality within \agroups{}, we compare expert
unions at matched batch sizes across all datasets on DP2 and DP4
(\Cref{fig:app-expert-union}).
\Grps{} co-locating agents with similar expert selections read
fewer experts, while other \grps{} generally remain close
to the baselines.
This variation reflects the selected placement's tradeoff among
expert-read cost, prefix retention, and prefill--decode interference.

\subsection{Eight DP Ranks}
\label{sec:appendix-dp8-mechanisms}

\begin{figure}[!tp]
  \centering
  \includegraphics{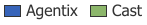}\\
  \vspace{-2.5pt}
  \hspace*{12.7bp}\subfigure[SWE-bench]{\hspace*{-12.7bp}\includegraphics{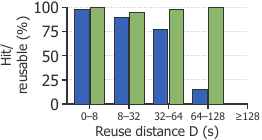}\hspace*{12.7bp}\label{fig:app-dp8-hit-by-distance-a}}\hspace*{-12.7bp}\null\hfill
  \hspace*{7.9bp}\subfigure[AppWorld]{\hspace*{-7.9bp}\includegraphics{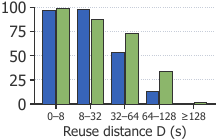}\hspace*{7.9bp}\label{fig:app-dp8-hit-by-distance-b}}\hspace*{-7.9bp}\null\\
  \hspace*{12.7bp}\subfigure[GDPval+GAIA]{\hspace*{-12.7bp}\includegraphics{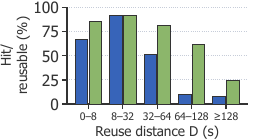}\hspace*{12.7bp}\label{fig:app-dp8-hit-by-distance-c}}\hspace*{-12.7bp}\null\hfill
  \hspace*{7.9bp}\subfigure[ALL]{\hspace*{-7.9bp}\includegraphics{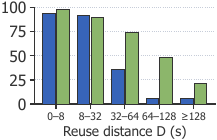}\hspace*{7.9bp}\label{fig:app-dp8-hit-by-distance-d}}\hspace*{-7.9bp}\null
\caption{Hit/reusable by reuse distance on each dataset with DP8~(8$\times$PRO~6000) at 13.2 tasks/min.}
  \Description{Four panels of grouped bars in a two-by-two grid, one per dataset, over five reuse-distance bins for Agentix and
    Cast. Between 64 and 128 seconds Cast hits 100, 34, 62, and 49 percent of the reusable tokens on SWE-bench, AppWorld,
    GDPval+GAIA, and ALL, and Agentix 15, 13, 10, and 6 percent; beyond 128 seconds Cast hits 25 and 22 percent on GDPval+GAIA and
    ALL and Agentix 8 and 6. Within 8 seconds both hit 67 to 100 percent.}
  \label{fig:app-dp8-hit-by-distance}
\end{figure}

\begin{figure}[!tp]
  \centering
  \includegraphics{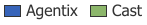}\\
  \vspace{-2.5pt}
  \hspace*{16.7bp}\subfigure[SWE-bench]{\hspace*{-16.7bp}\includegraphics{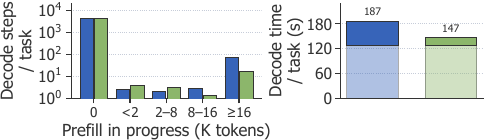}\hspace*{16.7bp}\label{fig:app-dp8-decode-exposure-a}}\hspace*{-16.7bp}\null\\
  \hspace*{16.7bp}\subfigure[AppWorld]{\hspace*{-16.7bp}\includegraphics{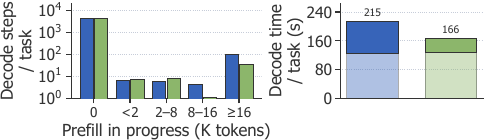}\hspace*{16.7bp}\label{fig:app-dp8-decode-exposure-b}}\hspace*{-16.7bp}\null\\
  \hspace*{16.7bp}\subfigure[GDPval+GAIA]{\hspace*{-16.7bp}\includegraphics{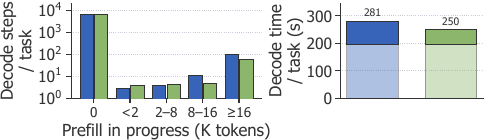}\hspace*{16.7bp}\label{fig:app-dp8-decode-exposure-c}}\hspace*{-16.7bp}\null\\
  \hspace*{16.7bp}\subfigure[ALL]{\hspace*{-16.7bp}\includegraphics{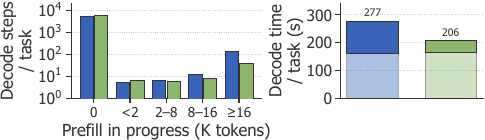}\hspace*{16.7bp}\label{fig:app-dp8-decode-exposure-d}}\hspace*{-16.7bp}\null
\caption{Prefill--decode interference on each dataset, as in \Cref{fig:eval-decode-exposure}, with DP8~(8$\times$PRO~6000) at 13.2 tasks/min.}
  \Description{Four pairs of panels, one above the other, one per dataset: decode steps per task by the missed-prefill size in
    progress on the same DP rank on a log axis, and decode time per task, for Agentix and Cast. With a prefill of 16K or more
    missed tokens in progress Cast runs 17, 36, 61, and 38 decode steps per task on SWE-bench, AppWorld, GDPval+GAIA, and ALL,
    and Agentix 74, 106, 99, and 136. Decode time per task is 147, 166, 250, and 206 seconds for Cast and 187, 215, 281, and 277
    for Agentix, of which steps with a prefill in progress take 18, 39, 54, and 43 seconds for Cast and 59, 89, 86, and 117 for
    Agentix.}
  \label{fig:app-dp8-decode-exposure}
\end{figure}

\begin{figure}[!tp]
  \centering
  \includegraphics{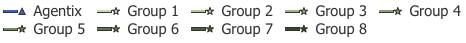}\\
  \vspace{-4.4pt}
  \hspace*{10.4bp}\subfigure[SWE-bench]{\hspace*{-10.4bp}\includegraphics{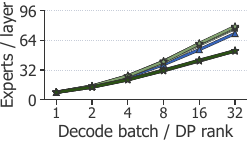}\hspace*{10.4bp}\label{fig:app-dp8-expert-union-a}}\hspace*{-10.4bp}\null\hfill
  \hspace*{6.0bp}\subfigure[AppWorld]{\hspace*{-6.0bp}\includegraphics{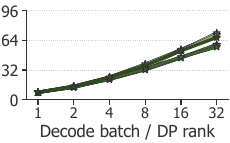}\hspace*{6.0bp}\label{fig:app-dp8-expert-union-b}}\hspace*{-6.0bp}\null\\
  \hspace*{10.4bp}\subfigure[GDPval+GAIA]{\hspace*{-10.4bp}\includegraphics{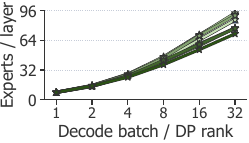}\hspace*{10.4bp}\label{fig:app-dp8-expert-union-c}}\hspace*{-10.4bp}\null\hfill
  \hspace*{6.0bp}\subfigure[ALL]{\hspace*{-6.0bp}\includegraphics{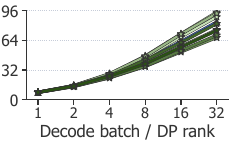}\hspace*{6.0bp}\label{fig:app-dp8-expert-union-d}}\hspace*{-6.0bp}\null
\caption{Active expert union per layer versus decode batch size per DP rank on each dataset with DP8~(8$\times$PRO~6000) at 13.2 tasks/min.}
  \Description{Four line charts in a two-by-two grid, one per dataset, of active experts per layer against the decode batch size
    per DP rank from 1 to 32, for Agentix and \sys{}'s eight agent groups, Group 1 to 8 in greens from light to dark. At 32 requests
    Agentix activates 71, 70, 86, and 84 experts per layer on SWE-bench, AppWorld, GDPval+GAIA, and ALL. On SWE-bench Groups 5 to 8
    activate 53, 26 percent fewer, and Groups 1 to 4 77 to 79; on AppWorld Groups 4 to 7 activate 57 to 60 and the others 67 to
    72; on GDPval+GAIA Groups 5 to 8 activate 71 to 77 and Groups 1 to 4 86 to 94; on ALL Groups 4, 5, 6, and 8 activate 67 to
    76 and Groups 1 to 3 and 7 82 to 94.}
  \label{fig:app-dp8-expert-union}
\end{figure}

To check whether the same effects persist at a larger scale,
we repeat the three analyses against Agentix on the DP8 run
(\Cref{fig:app-dp8-hit-by-distance,fig:app-dp8-decode-exposure,fig:app-dp8-expert-union}).
\sys{} preserves more long-distance reuse, reduces decoding's
exposure to concurrent prefill, and co-locates prefill-heavy agents
into \grps{} with smaller expert unions.

\subsection{Prefix Cache GC on Each Dataset}
\label{sec:appendix-gc}

\begin{figure}[!tp]
  \centering
  \includegraphics{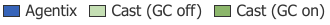}\\
  \vspace{-2.5pt}
  \hspace*{13.9bp}\subfigure[Mean call latency]{\hspace*{-13.9bp}\includegraphics{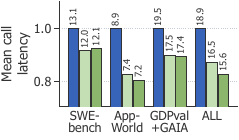}\hspace*{13.9bp}\label{fig:app-gc-metrics-a}}\hspace*{-13.9bp}\null\hfill
  \hspace*{14.0bp}\subfigure[P99 call latency]{\hspace*{-14.0bp}\includegraphics{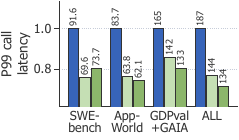}\hspace*{14.0bp}\label{fig:app-gc-metrics-b}}\hspace*{-14.0bp}\null\\
  \hspace*{13.9bp}\subfigure[Mean E2E JCT]{\hspace*{-13.9bp}\includegraphics{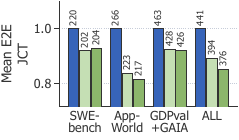}\hspace*{13.9bp}\label{fig:app-gc-metrics-c}}\hspace*{-13.9bp}\null\hfill
  \hspace*{14.0bp}\subfigure[P99 E2E JCT]{\hspace*{-14.0bp}\includegraphics{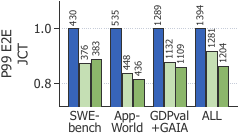}\hspace*{14.0bp}\label{fig:app-gc-metrics-d}}\hspace*{-14.0bp}\null\\
  \hspace*{13.9bp}\subfigure[Prefix-cache hit rate]{\hspace*{-13.9bp}\includegraphics{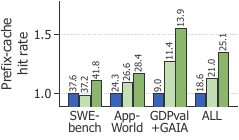}\hspace*{13.9bp}\label{fig:app-gc-metrics-e}}\hspace*{-13.9bp}\null\hfill
  \hspace*{14.0bp}\subfigure[TPOT]{\hspace*{-14.0bp}\includegraphics{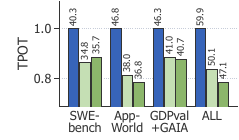}\hspace*{14.0bp}\label{fig:app-gc-metrics-f}}\hspace*{-14.0bp}\null
\caption{Agentix and \sys{} with Prefix Cache GC off and on, on each dataset with DP4~(4$\times$PRO~6000) at 5.4 tasks/min. Bars show ratios to Agentix, with values above them.}
  \Description{Six bar charts in three rows of two with three bars, Agentix and Cast with GC off and on, for each of SWE-bench,
    AppWorld, GDPval+GAIA, and ALL at 5.4 tasks/min, relative to Agentix with each value above its bar. (a) Mean call latency:
    Agentix 13.1, 8.9, 19.5, and 18.9 seconds; Cast without GC 12.0, 7.4, 17.5, and 16.5; with GC 12.1, 7.2, 17.4, and 15.6. (b)
    P99 call latency: Agentix 91.6, 83.7, 165, and 187 seconds; Cast without GC 69.6, 63.8, 142, and 144; with GC 73.6, 62.1, 133,
    and 134. (c) Mean E2E JCT: Agentix 220, 266, 463, and 441 seconds; Cast without GC 202, 223, 428, and 394; with GC 204, 217,
    426, and 376. (d) P99 E2E JCT: Agentix 430, 535, 1,289, and 1,394 seconds; Cast without GC 376, 448, 1,132, and 1,281; with GC
    383, 436, 1,109, and 1,204. (e) Prefix-cache hit rate: Agentix 37.6, 24.3, 9.0, and 18.6 percent; Cast without GC 37.2, 26.6,
    11.4, and 21.0; with GC 41.8, 28.4, 13.9, and 25.1. (f) TPOT: Agentix 40.3, 46.8, 46.3, and 59.9 milliseconds; Cast without GC
    34.8, 38.0, 41.0, and 50.2; with GC 35.7, 36.8, 40.7, and 47.1.}
  \label{fig:app-gc-metrics}
\end{figure}

\begin{figure}[!tp]
  \centering
  \includegraphics{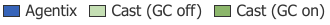}\\
  \vspace{-2.5pt}
  \hspace*{12.7bp}\subfigure[SWE-bench]{\hspace*{-12.7bp}\includegraphics{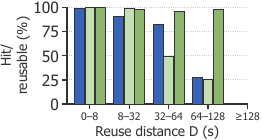}\hspace*{12.7bp}\label{fig:app-gc-hit-by-distance-a}}\hspace*{-12.7bp}\null\hfill
  \hspace*{5.6bp}\subfigure[AppWorld]{\hspace*{-5.6bp}\includegraphics{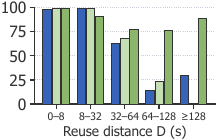}\hspace*{5.6bp}\label{fig:app-gc-hit-by-distance-b}}\hspace*{-5.6bp}\null\\
  \hspace*{12.7bp}\subfigure[GDPval+GAIA]{\hspace*{-12.7bp}\includegraphics{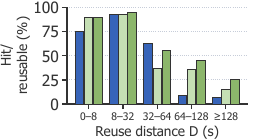}\hspace*{12.7bp}\label{fig:app-gc-hit-by-distance-c}}\hspace*{-12.7bp}\null\hfill
  \hspace*{5.6bp}\subfigure[ALL]{\hspace*{-5.6bp}\includegraphics{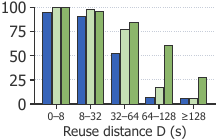}\hspace*{5.6bp}\label{fig:app-gc-hit-by-distance-d}}\hspace*{-5.6bp}\null
\caption{Hit/reusable by reuse distance for Agentix and for \sys{} with Prefix Cache GC off and on, on each dataset with DP4~(4$\times$PRO~6000) at 5.4 tasks/min.}
  \Description{Four panels of grouped bars in a two-by-two grid, one per dataset, over five reuse-distance bins for Agentix and
    for Cast with Prefix Cache GC off and on at 5.4 tasks/min. Between 64 and 128 seconds Agentix hits 27.9, 14.2, 9.3, and 7.2
    percent of the reusable tokens on SWE-bench, AppWorld, GDPval+GAIA, and ALL, Cast without GC 25.6, 23.0, 36.0, and 16.8
    percent, and Cast with GC 97.8, 76.4, 45.0, and 60.4 percent. Beyond 128 seconds on GDPval+GAIA and ALL, Agentix hits 7.1 and
    6.1 percent, Cast without GC 15.5 and 6.2, and Cast with GC 25.6 and 27.3. Between 32 and 64 seconds GC changes Cast's share
    from 49.2 to 96.3 percent on SWE-bench, from 67.6 to 77.0 on AppWorld, from 36.7 to 55.7 on GDPval+GAIA, and from 77.2 to
    84.7 on ALL.}
  \label{fig:app-gc-hit-by-distance}
\end{figure}

To isolate GC's benefit beyond placement, we toggle GC on
DP4~(4$\times$PRO~6000) at 5.4 tasks/min
(\Cref{fig:app-gc-metrics,fig:app-gc-hit-by-distance}).
GC-on results are from the main evaluation, while GC-off results
disable GC under the same configuration.
Agentix is included for reference.

Across all four datasets, enabling GC raises prefix-cache hit rate by
1.9--4.6 percentage points by retaining blocks reused beyond 32\,s.
This lowers mean call latency and mean E2E JCT on AppWorld,
GDPval+GAIA, and ALL, while SWE-bench gains 4.6 percentage points in
hit rate with nearly unchanged latency.

\section{Additional Results}
\label{sec:appendix-baselines}
\setcounter{figure}{0}
\renewcommand{\thefigure}{G.\arabic{figure}}

\subsection{Comparison with KVFlow}
\label{sec:appendix-kvflow}

\begin{figure}[!tp]
  \centering
  \includegraphics{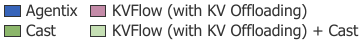}\\
  \vspace{-2.3pt}
  \hspace*{15.6bp}\subfigure[Mean call latency]{\hspace*{-15.6bp}\includegraphics{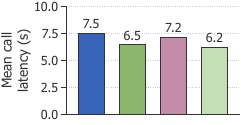}\hspace*{15.6bp}\label{fig:app-kvflow-cast-a}}\hspace*{-15.6bp}\null\hfill
  \hspace*{14.7bp}\subfigure[Mean E2E JCT]{\hspace*{-14.7bp}\includegraphics{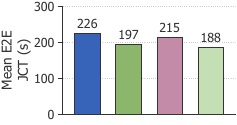}\hspace*{14.7bp}\label{fig:app-kvflow-cast-b}}\hspace*{-14.7bp}\null\\
  \hspace*{15.6bp}\subfigure[P99 call latency]{\hspace*{-15.6bp}\includegraphics{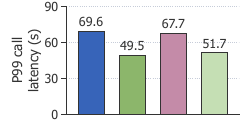}\hspace*{15.6bp}\label{fig:app-kvflow-cast-c}}\hspace*{-15.6bp}\null\hfill
  \hspace*{14.7bp}\subfigure[Prefix-cache hit rate]{\hspace*{-14.7bp}\includegraphics{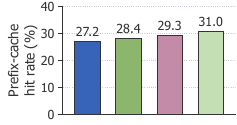}\hspace*{14.7bp}\label{fig:app-kvflow-cast-d}}\hspace*{-14.7bp}\null
\caption{Agentix, \sys{}, KVFlow, and KVFlow + \sys{} on AppWorld with DP4~(4$\times$PRO~6000) at 4.2 tasks/min.}
  \Description{Four bar charts in a two-by-two grid with four bars each, Agentix, Cast, KVFlow with KV offloading, and KVFlow
    with KV offloading and Cast's placement: mean call latency 7.5, 6.5, 7.2, and 6.2 seconds, mean E2E JCT 226, 197, 215, and 188
    seconds, P99 call latency 69.6, 49.5, 67.7, and 51.7 seconds, and prefix-cache hit rate 27.2, 28.4, 29.3, and 31.0 percent.}
  \label{fig:app-kvflow-cast}
\end{figure}

To evaluate agent placement together with KV offloading,
we apply \sys{}'s placement to KVFlow on AppWorld at
4.2 tasks/min on DP4~(4$\times$PRO~6000)
(\Cref{fig:app-kvflow-cast}).
We retain KVFlow's SGLang servers and offloading, routing each
call to the GPU specified by the placement.
Beyond the mean call latency and mean E2E JCT reported in
\Cref{subsec:eval-kvflow}, we compare P99 call latency and
prefix-cache hit rate, including Agentix for reference.

\subsection{Prefill--Decode Disaggregation}
\label{sec:appendix-pd}

\begin{figure}[!tp]
  \centering
  \includegraphics{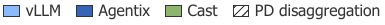}\\
  \vspace{-2.5pt}
  \hspace*{16.3bp}\subfigure[Mean call latency]{\hspace*{-16.3bp}\includegraphics{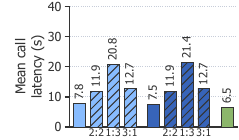}\hspace*{16.3bp}\label{fig:app-pd-a}}\hspace*{-16.3bp}\null\hfill
  \hspace*{16.3bp}\subfigure[P99 call latency]{\hspace*{-16.3bp}\includegraphics{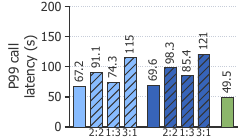}\hspace*{16.3bp}\label{fig:app-pd-b}}\hspace*{-16.3bp}\null\\
  \hspace*{16.3bp}\subfigure[Mean E2E JCT]{\hspace*{-16.3bp}\includegraphics{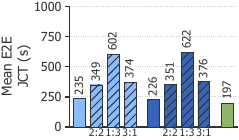}\hspace*{16.3bp}\label{fig:app-pd-c}}\hspace*{-16.3bp}\null\hfill
  \hspace*{16.3bp}\subfigure[P99 E2E JCT]{\hspace*{-16.3bp}\includegraphics{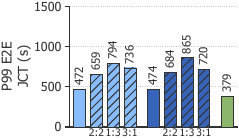}\hspace*{16.3bp}\label{fig:app-pd-d}}\hspace*{-16.3bp}\null\\
  \hspace*{16.3bp}\subfigure[Prefix-cache hit rate]{\hspace*{-16.3bp}\includegraphics{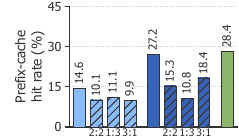}\hspace*{16.3bp}\label{fig:app-pd-e}}\hspace*{-16.3bp}\null\hfill
  \hspace*{16.3bp}\subfigure[TPOT]{\hspace*{-16.3bp}\includegraphics{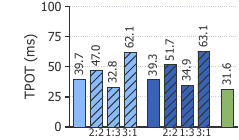}\hspace*{16.3bp}\label{fig:app-pd-f}}\hspace*{-16.3bp}\null
\caption{Prefill--decode (PD) disaggregation on AppWorld with DP4~(4$\times$PRO~6000) at 4.2 tasks/min. Hatched bars show vLLM and Agentix with PD
    disaggregation at the \mbox{prefill\,:\,decode} GPU split under each bar.}
  \Description{Six bar charts in three rows of two, (a) mean and (b) P99 call latency, (c) mean and (d) P99 E2E JCT, (e)
    prefix-cache hit rate and (f) TPOT, with nine bars each: vLLM, vLLM with PD disaggregation at 2:2, 1:3, and 3:1 prefill to
    decode GPUs, Agentix, Agentix with PD disaggregation at the same three splits, and \sys{}. Mean call latency is 7.8, 11.9, 20.8,
    and 12.7 seconds for vLLM and its three splits, 7.5, 11.9, 21.4, and 12.7 for Agentix and its splits, and 6.5 for \sys{}; P99
    call latency 67.2, 91.1, 74.3, and 115; 69.6, 98.3, 85.4, and 121; and 49.5 seconds; mean E2E JCT 235, 349, 602, and 374; 226,
    351, 622, and 376; and 197 seconds; P99 E2E JCT 472, 659, 794, and 736; 474, 684, 865, and 720; and 379 seconds; prefix-cache
    hit rate 14.6, 10.1, 11.1, and 9.9; 27.2, 15.3, 10.8, and 18.4; and 28.4 percent; and TPOT 39.7, 47.0, 32.8, and 62.1; 39.3,
    51.7, 34.9, and 63.1; and 31.6 milliseconds.}
  \label{fig:app-pd}
\end{figure}

To test whether PD disaggregation is more effective than locality-aware
agent placement in our setting, we run vLLM and Agentix with four
PRO~6000 GPUs split into prefill and decode resources at
2:2, 1:3, and 3:1 on AppWorld at 4.2 tasks/min
(\Cref{fig:app-pd}).
We compare these configurations with the same systems running
both phases together and with \sys{}.

Every evaluated split increases mean and P99 call latency
and E2E JCT and lowers prefix-cache hit rate relative to
the corresponding co-located system.
A phase becomes the bottleneck when its allocated resources
cannot accommodate its load.
\sys{} reduces interference through \grp{} composition
while retaining both phases on every DP rank.

\subsection{Proactive Inter-Call KV Migration}
\label{sec:appendix-kv-migration}

\begin{figure}[!h]
  \centering
  \includegraphics{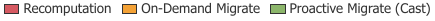}\\
  \vspace{-1.5pt}
  \hspace*{11.5bp}\subfigure[TTFT by prefix length]{\hspace*{-11.5bp}\includegraphics{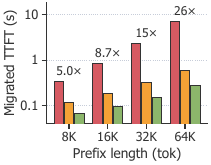}\hspace*{11.5bp}\label{fig:app-mig-a}}\hspace*{-11.5bp}\null\hfill
  \hspace*{10.0bp}\subfigure[SWE-bench swap]{\hspace*{-10.0bp}\includegraphics{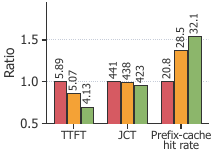}\hspace*{10.0bp}\label{fig:app-mig-b}}\hspace*{-10.0bp}\null
  \caption{Proactive KV migration on DP2~(2$\times$PRO~6000):
  (a)~migrated-call TTFT across prefix lengths (8K--64K);
  (b)~transition-window TTFT and cache hit rate, and normalized
  whole-run JCT during a 40-task SWE-bench placement swap.}
  \label{fig:app-mig}
\end{figure}

To evaluate how migration strategies affect prefix-cache reuse during
placement updates, we compare cold recomputation, synchronous
on-demand migration, and proactive inter-call migration on
DP2~(2$\times$PRO~6000) (\Cref{fig:app-mig}).
Across 8K--64K prefix lengths, proactive migration overlaps D2H/H2D
copying with inter-call gaps and reduces migrated-call TTFT by
5.0$\times$--25.8$\times$ over recomputation.
In a controlled 40-task SWE-bench placement swap, proactive migration
reduces transition-window TTFT by 29.9\%, raises prefix-cache hit rate
by 11.3 percentage points, and lowers whole-run mean E2E JCT over
recomputation.
On-demand migration instead stalls the first migrated call on
synchronous transfer.

\end{document}